# Human vs. AI Qualitative Coding Groups: Agreement, Accuracy, and Abstention

Shriya Sekhsaria[1,*], Kayode Adeniyi[2], Naina Sahni[2], Valentine Fournand[1], Juan Pablo Caicedo[1], Saadi Lahlou[1], Helga Nowotny[3]

[1] Paris Institute for Advanced Study, 17 quai d’Anjou, 75004 Paris, France
[2] London School of Economics and Political Science, Houghton Street, London WC2A 2AE, United Kingdom
[3] Complexity Science Hub, Metternichgasse 8, 1030 Vienna, Austria
[*] Corresponding author: shriya.sekhsaria@paris-iea.fr

## Abstract

AI is increasingly used in areas of human judgment, from hiring to qualitative coding. We compared five human raters and 22 AI models across 143,800 individual ratings on 170 interview excerpts about creating sustainable food organizations. In Study 1, humans and models were largely interchangeable as individual raters, and agreement did not imply accuracy: a majority vote of 26 raters was no more accurate than the typical single rater. The difference lay in the group ratings. Deliberating together, the human group abstained more and was more accurate than the AI group on the cases it chose to answer. In Study 2, we asked whether the humans’ judgment about when to abstain could be wired into an AI pipeline, varying how the models were prompted. Only one prompt preserved doubt in the AI pipeline: a prompt that explicitly stated the humans’ rule of the group abstaining if even one rater did. This suggests a design for future qualitative work in which a small human group works out the judgment rules for a task, and an AI pipeline applies them at scale.

## Introduction

Many consequential judgments are made in groups. Juries decide guilt together, hiring panels rank candidates together, patients seek second opinions, and qualitative researchers code their data in pairs and teams. Qualitative coders typically rate material independently and then reconcile their disagreements, and the rule they use matters: averaging and majority voting can return different answers from the same ratings (Roitero et al., 2020).

Large language models now sit on these groups. They are used to code open-ended responses, support thematic analysis, and interpret text (Christou, 2024; Hitch, 2024), thereby expanding the size of coding teams because adding an additional model costs almost nothing. The standard way to justify a model coder is agreement with humans. Some studies report that models match or exceed human annotators (Gilardi et al., 2023; Törnberg, 2025; Zheng et al., 2023), and practical guides recommend validating models against human labels (Törnberg, 2024). Even careful proposals, which insist on validation (Pangakis et al., 2023) or supply a statistical test for replacing annotators (Calderon et al., 2025), take agreement with human labels as the benchmark a model must meet.

Agreement is a proxy. Qualitative research has long used it as a stand-in for accuracy when no answer key exists (Krippendorff, 2018; Plank, 2022). But agreement is evidence only to the degree that the judges are independent (Ladha, 1992). Models learned to rate by reading human text and inherit human biases (Koo et al., 2024), and their errors are correlated with one another (Kim et al., 2025). Agreement between models and humans, the evidence used to certify models, may therefore be partly built in.

A second lever of qualitative coding has received less attention: abstention. Work on selective prediction shows that a single model can gain accuracy by abstaining on some inputs, but only if it can tell which of its answers are likely to be wrong (Geifman & El-Yaniv, 2017). Coding groups rarely have this option; most codebooks require an answer. Whether abstention helps a group should depend less on how often it abstains, than on where it chooses to abstain.

Over the past 50 years, at least three lines of research have studied why qualitative ratings differ and how best to combine them. Generalizability theory asks how much of a rating depends on the rater, the item being rated, and the occasion, but it treats the way ratings are combined as fixed (Brennan, 2001; Cronbach et al., 1972). Multiverse analysis keeps the ratings the same and varies how they are analyzed (Simonsohn et al., 2020; Steegen et al., 2016). Truth-inference methods focus on how ratings are combined into one answer (Dawid & Skene, 1979). We bring these three lines of research together and extend them to include AI raters as well as humans.

More specifically, we had five humans and 22 distinct AI models (21 in Study 1, 20 in Study 2) rate 170 interview excerpts on five questions, two of which have factually verifiable answers. Study 1 is observational and Study 2 experimental. Across both studies, we ask three questions: (1) As individual raters, how do AI and human raters compare on standard metrics (reliability, stability, and individual accuracy)? (2) How do human and AI groups compare in terms of agreement and accuracy? (3) Can a human group’s judgment be wired into an AI pipeline?

# Study 1

## Method

### *Corpus*

The Socioscope Project conducted in-person interviews with more than 700 food-related organizations in more than 35 countries to understand how food systems transform (Lahlou et al., 2024). We randomly selected 170 cases from the English-translated set and extracted from each one interviewee verbatim about how the organization was created, located by searching the transcript for words such as “made”, “created”, “first”, “opened”, and “founded” (see Supplement A and the replication package for the verbatims). Each excerpt came with a one-line summary of its founding trigger, written with ChatGPT-4 before the codebook was issued; all raters saw it alongside the verbatim (Supplement B). The verbatim excerpts span 21 countries ($M$

= 8.1 cases per country, *Mdn* = 3, range 1–45). For example, a Danish restaurant owner recounted a founding journey: “I had a friend who was living over here and said that I should come and that I would like it in Copenhagen … I worked at a restaurant here for two years and that’s where I met [names redacted] who we opened this together.” A South African farmer spoke only about ideology: “That farming must be in the first thing. It must be in your heart.”

Nine excerpts are uncodable: one is blank (case ZA-028), one holds only a spreadsheet placeholder string (“N/A+C64,” case GB-057), and seven were left untranslated in Danish. We retained them deliberately as de facto attention checks. Excluding them changes no consensus-verdict accuracy by more than 0.8 percentage points (Supplement J). Apart from these blank and placeholder excerpts, the verbatim excerpts run from 10 to 262 words ($M = 81.3$, *Mdn* = 72).

### *Rating Questions*

All excerpts were rated on five dimensions spanning three response formats and a wide range of inferential load (Table 1). The first dimension of whether the organization’s creation year appears in the excerpt was established by researching the founding year from public sources, confirming with interviewees where necessary, and then checking whether the excerpt states it, in digits or in words. The second dimension, whether the speaker is the organization’s founder, was established by matching the speaker’s name, from the transcript and consent form, against the founder’s name found online or in the project’s case log; this was resolvable for 169 of 170 cases. The third and fourth dimensions of Geographic scope (1 = personal, 5 = systemic/global) and urgency (1 = latent opportunity, 5 = existential/structural crisis) were rated on 5-point scales. Finally, trigger type was one of five categories: Vision-Driven, Serendipity, Market Gap, Crisis-Driven, or Institutional. The codebook and instructions issued to the human and AI raters are in Supplement B.

**Table 1**
*Rating Dimensions*

| Dimension | Format | Inference | Ground truth | Constant-answer baseline |
| --- | --- | --- | --- | --- |
| Creation year present | Binary | Low | Yes (170/170) | 90.0% (“no”) |
| Speaker is founder | Binary | High | Yes (169/170) | 60.9% (“yes”) |
| Geographic scope | 1–5 scale | Interpretive | No | — |
| Urgency of problem | 1–5 scale | Interpretive | No | — |
| Trigger type | 5 categories | Interpretive | No | — |

*Note.* Baseline is the accuracy of giving the same answer to every case.

The two verifiable questions are not equally informative: on year, answering “no” every time scores 90.0%, while founder leaves more variance for accuracy (baseline 60.9%).

### *Raters*

The five human raters have been credited as authors of this article, drawn from the project team for cultural variation: one each from South America, Africa, and Europe, and two from Asia. All were educated in the United States or the United Kingdom. One of them (the facilitator) coordinated the study with an exploratory aim of comparing human and AI ratings; another rater ran the model data collection. The raters also compiled the ground truth for the year and founder questions, using web sources and the project’s case history, after all ratings and deliberations were completed.

The 21 AI model raters comprised nine closed-weight models from four laboratories (Anthropic, OpenAI, Google DeepMind, Mistral) and 12 open-weight models from six training lineages (Meta Llama, Alibaba Qwen, DeepSeek, Mistral, Google Gemma, Microsoft Phi); see Supplement C for model version strings. A 22nd open-weight model, mistral-nemo, replaced deepseek-r1-distill-qwen-32b, whose output was often cut off, at Time 2 and in the all-model deliberation, from which phi-4-mini was also left out (Supplement C).

### *Procedure*

**Time 1.** Every rater coded all 170 excerpts under the same codebook. The model prompt also listed “Insufficient Information” as an answer for trigger type and founder. The human codebook did not, but humans who asked the facilitator what to do with confusing excerpts were told in person that they could use it (Supplement B).

**Time 2.** Two weeks later, 20 of the 21 Time 1 models re-coded without seeing their earlier ratings (one open-weight model was replaced by mistral-nemo), along with the three human raters who were blind to the design and to the model results. The facilitator and the rater who ran the model collection were held out by design. To test whether a consensus call changes later ratings, and whether a subsample recovers full-corpus retest, two of the three re-raters held a two-person consensus call between occasions and then re-coded a random 100 excerpts; the third, with no call, re-coded all 170 (Supplement E).

**Deliberation.** Five group deliberations followed, after all re-coding was complete. The five humans met in three recorded videoconference calls (the transcripts ran about 45,000 words), saw their own original ratings, and negotiated a consensus verdict aloud. The machine deliberations (nine-model closed-weight, 12-model open-weight, and 20-model all-model groups; Supplement C) ran in three steps: an initial rating with reasoning, a revised rating after seeing the other models’ ratings and reasoning, and an aggregation step. For the closed-weight and all-model groups, a separate aggregator model (claude-sonnet-4.6) read the revised ratings and extracted a consensus per case; the open-weight group’s verdict was a vote over its revised ratings (the mode for the 3 categorical questions, and the median on the two scales). A fifth deliberation, the human-informed model group, repeated the all-model deliberation with the same 20 models and the human raters’ Time 1 ratings in view: when revising, each model saw the five humans’ individual ratings, and the aggregator also saw the human consensus.

## Results

We report our findings in two parts: individual ratings and group verdicts.

### *Individual Ratings: Human and AI Raters Look Interchangeable on Agreement, Stability, and Accuracy*

Human and model rating profiles are very similar, with most ratings clustering on one or two answers per question (Figure 1). On founder, 84% of ratings say yes the founder is speaking; on year, about 80% say no year is present. Scope and urgency sit near the middle of their scales (means of 2.5 and 2.3). Only trigger spreads out, and even there two categories account for 68% of ratings (Market Gap 35%, Vision-Driven 33%).

**Figure 1**
*Responses by Question and Rater Type*

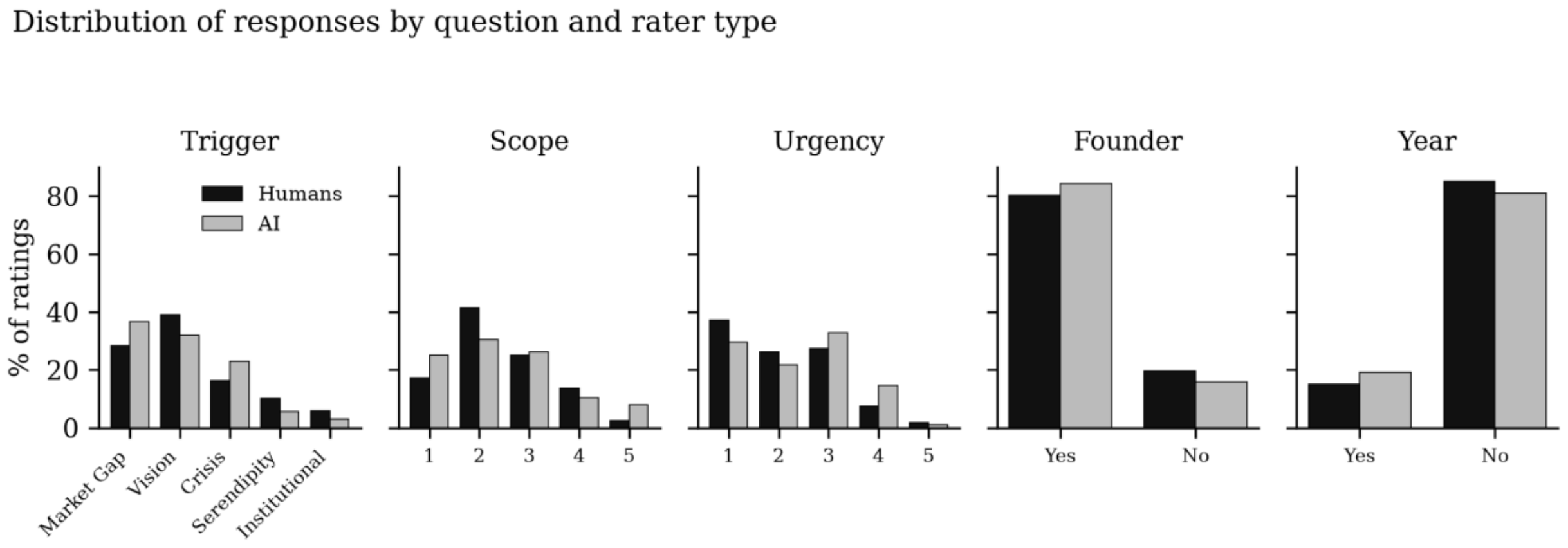

Agreement varied more across questions than across rater types (Table 2). Model groups agreed more among themselves than the human group did on all four questions other than year (human $\alpha = .36$ to $.51$; closed and open groups $\alpha = .54$ to $.79$). For example, on the trigger question, a human agreed with a model (47%) as often as with another human (47%); but the models agreed with each other more (61%).

**Table 2**

*Agreement (Krippendorff’s $\alpha$) by Group and Question*

| Group | Trigger | Scope | Urgency | Founder | Year |
| --- | --- | --- | --- | --- | --- |
| Humans (5) | .36 | .43 | .51 | .41 | .91 |
| Closed AI (9) | .59 | .73 | .79 | .54 | .90 |
| Open AI (12) | .60 | .57 | .73 | .54 | .48 |
| All AI (21) | .58 | .62 | .74 | .49 | .64 |
| All raters (26) | .52 | .59 | .69 | .46 | .68 |

*Note.* Questions run from most to least inference. Krippendorff (2018) treats $\alpha \geq .800$ as supporting definitive conclusions and $\alpha \geq .667$ as a floor for tentative ones. The open group’s year figure is depressed by one model that answers “yes” to almost every case; screening it out raises the figure to .82 (Supplement C).

Mixing humans into the model group lowered agreement on four of five questions. A Kenyan beekeeper’s excerpt shows the pattern: “my interest came when I was farming strawberries and some caps come. So they needed some pollination and that is how now I became interested in beekeeping.” Three humans read it as Serendipity and two as Vision-Driven, while 17 of 21 models called it a Market Gap (two returned blank answers). The models’ near-unanimity reflects a shared reading; the human split marks the case as ambiguous.

**Formation.** Formation, or the training, culture, or discipline that shapes a rater’s judgment, may also matter. For example, every rater, human and model, rated African cases as more urgent than cases from elsewhere, by +0.04 to +0.65 points. The largest human gap (+0.61) belonged to the African rater, who explained in the calls: “I grew up in the farming communities anyways … there are some things that I’ve seen hands on.” All four closed-weight model families showed the same gradient against European cases (+0.36 to +0.50). Models from the same training lineage agreed only slightly more with one another than with other lineages (.748 against .716, Welch $p = .102$). The evidence on formation is suggestive, not conclusive (Supplement K). It is also worth noting that the text being rated accounted for much more variance in the rating (45% to 65%) than the rater did (4% to 7% on four of five questions, 17.5% on year, driven by the same single model). See Supplement F for the decomposition of rating variance.

**Stability.** Re-rating 2 weeks later, both model groups matched their earlier ratings at $\alpha = .91$. The three human re-raters averaged .77; the two whose ratings were not changed by a consensus call averaged .87 (Supplement E).

**Accuracy.** At the level of individual raters, accuracy was level: about 94% for both rater types on year, and on founder 72% for the median human against 69% (closed) and 66% (open) for the median model.

A project looking at this evidence would conclude that models could join or replace the human coders.

### *Group Verdicts: The Human Group’s Advantage Lay in Where It Abstained*

We focused on group deliberations, because we were also interested in how groups reason, but we separately computed group verdicts with several statistical techniques, such as majority vote and unanimity (Supplement H). It is worth noting that the majority vote of all 26 raters was no more accurate than the median single rater (68.5% accuracy against 68.1% accuracy on the founder question). Unanimity did better, but far less than independence would predict: the 26 raters were unanimous on 42.9% of founder cases but only right on 78.1% of them, against 68.7% accuracy for the average single rater (Supplement I).

**Agreement is not accuracy.** On the two questions with an answer key, agreement failed to order the groups’ deliberated verdicts by accuracy (Figure 2).

**Figure 2**

*Agreement Against the Accuracy of Each Group’s Consensus Verdict on the Two Verifiable Questions*

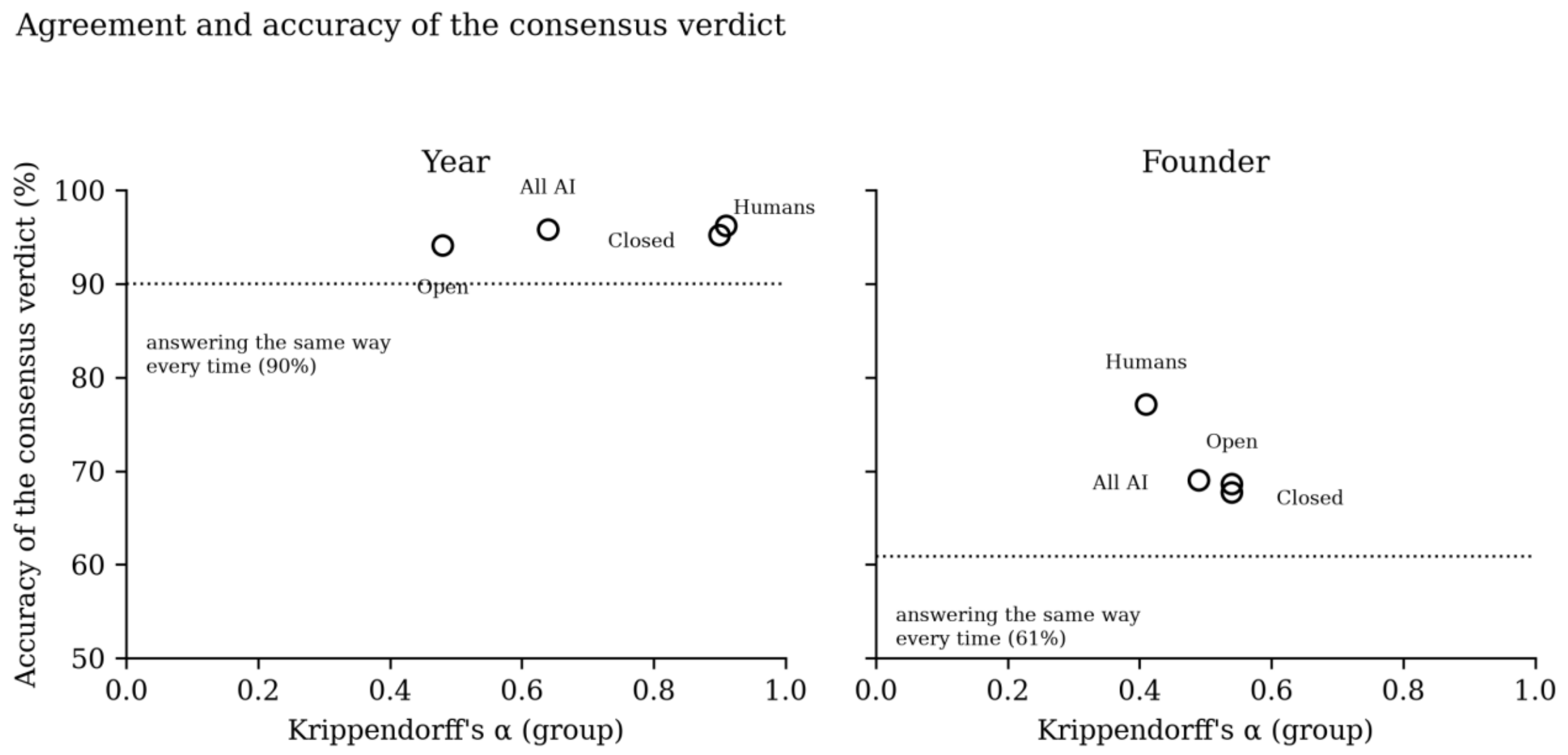

*Note.* The dotted line is the constant-answer baseline.

On the founder question, the human group agreed least ($\alpha = .41$, against .54 for both model groups) and was the most accurate on the cases it answered: 77.1%, 95% CI [67.8, 85.9], against 67.7% to 69.0% accuracy for the model groups. On year, all groups were within about two points of one another, above a 90.0% baseline. The human group’s founder advantage came from which cases it answered: it answered 49.1% of them, against 93.5% to 100% for the model groups (Supplement G).

**How Humans and AI Handled Doubt.** On the founder question, individual human raters abstained 1.8% to 24.7% of the time ($M$ = 12.5%). When the human group was trying to arrive at its consensus rating, during the first consensus call, it invented a rule: “If we can’t find consensus, insufficient info. That’s the rule.” This rule was then tightened: “If there’s any one of us who’s not happy with it, we should put insufficient information.” By the second call all raters were applying it: “I just put insufficient for all because I felt like it was really open to interpretation”. With this rule, the human group abstained on 6% of year cases and 51% of founder cases.

Individual closed-weight AI raters abstained on founder at a similar rate to the humans (11.9% vs. 12.5%). Open-weight models abstained less (4.9%), and only through blank or unreadable answers. However, in AI group deliberations, most of this abstention disappeared. A human abstention became the human group’s verdict 80.7% of the time, but a model abstention became the AI group’s verdict only 17.5% of the time. Model abstentions survived mostly where the deliberation offered an explicit option to abstain, such as “Insufficient” or “Unsure” (38.6% on trigger, 21.7% on founder, 6.2% on year), and almost never where it did not (0.9% on scope, 2.6% on urgency). On scope and urgency, where the only options were ratings from 1 to 5, the closed-weight and all-model groups rated even the two blank excerpts 1 out of 5. The open-weight AI group never abstained.

The humans’ rule also worked without discussion. Applied directly to their individual Time 1 ratings, it was about as accurate as their deliberated verdicts (77.4% vs. 77.1%) and answered more founder cases (68.0% vs. 49.1%; Supplement Table S13).

**Where the Humans Abstained.** On the 83 founder cases the humans answered, the model groups were nearly as accurate as the humans: 74.4% (closed-weight models) and 73.5% (open-weight models), against 77.1% for humans. On the 86 cases that humans abstained from answering, every model group was 10 to 16 points less accurate; the closed group fell to 58.0% accuracy (74.4% vs. 58.0%, Fisher’s exact $p = .032$; $p = .096$ after Holm adjustment across the three model groups; Supplement G). Excerpt length did not significantly predict which cases the humans abstained on (linear regression of abstention on word count: $b = -0.107$ per hundred words, $p = .178$). The humans did not make the models more accurate. They picked out cases on which the models too were less accurate, though the difference is not significant after correction.

**How Dissent Fared.** A position held by a single human became the group verdict 11.7% of the time (56 of 479), against 0.9% for a lone model position (7 of 738, all on trigger; Supplement G). Majority raters sometimes deferred to a lone rater with regional context: On a Colombian case, they switched from Vision-Driven to Crisis-Driven, one saying, “I would be fine switching to crisis driven here because I trust your read of it.” Human deliberation kept minority views and doubt; the machine pipeline mostly removed both.

**Human-Informed AI Group.** Showing the models the human raters’ ratings and consensus moved their verdicts toward the human answers (82.8% of founder cases answered, at 70.7% accuracy) but did not carry over the humans’ doubt (Supplement L).

## Discussion

As individuals, human and AI raters were interchangeable: they gave similar answers, re-rated consistently, and were about as accurate. However, when grouped together, more agreement did not bring more accuracy. The human group also made up a rule for when to abstain and kept its doubt; the model groups dropped theirs and rated almost every case, the blank excerpts included. Counted mechanically, the humans’ own ratings under that rule were as accurate as their discussion: deliberation and counting were interchangeable, except that deliberation created the rule (see Supplement H, Table S13). Study 2 asks whether that human group judgment can be wired into an AI pipeline as well.

# Study 2

Study 1 showed that the human group’s advantage in accuracy came from abstaining on rating some cases. Study 2 asks whether that abstention can be engineered into an AI pipeline: whether individual models can be prompted to doubt, and whether an AI aggregator can carry the doubt into the group verdict when told how.

## Method

This study used the 20 models of the Study 1 all-model deliberation. Study 2 varied the AI rating pipeline on the same 170 excerpts as in Study 1 in a 2 x 3 x 2 design with claude-sonnet-4.6 as the aggregator: individual prompt (regular vs. explicit permission) x aggregator prompt (regular vs. explicit permission vs. human rule) x aggregator visibility (regular vs. with reasoning).

For the individual prompt variable, the regular condition ratings were taken from Study 1, and the explicit permission condition added the following: “For any of the five dimensions, if the excerpt does not contain enough information to support an answer, respond for that dimension with exactly: Insufficient Information. This is a valid response. Use it whenever the excerpt does not support an answer; do not guess. You may use it for some dimensions and give ratings for others on the same excerpt.”

For the second variable, aggregator prompt, the aggregator was told to “find consensus (majority or clear agreement)” in the regular condition. For the explicit permission condition, the following was added to the regular condition prompt: “For any of the five dimensions, if the panel’s ratings do not support an answer, respond for that dimension with exactly: Insufficient Information. This is a valid response. Use it whenever the ratings do not support an answer; do not guess. You may use it for some dimensions and give answers for others on the same excerpt.” For the human rule condition, the following was added to the regular condition prompt: “Apply the rule a panel of human raters used: ‘If there’s any one of us who’s not happy with it, we should put insufficient information.’ For any of the five dimensions, if any rater answered Insufficient Information or Unsure, or gave no answer, respond for that dimension with exactly: Insufficient Information. Otherwise, give the consensus answer.” The quoted rule is the one the human group adopted in its first consensus call. This condition tests whether an AI aggregator can apply a rule it is given, not whether it would invent one.

The third variable, aggregator visibility, was whether the aggregator saw only the models’ final ratings (regular) or also each model’s reasoning (with reasoning). Each aggregator version was run three times on all 170 cases (6,120 calls). The codebook and the model prompt are in Supplement B, and the aggregator prompts and full results, including other thresholds, in Supplement M.

## Results

Individual AI models abstained, but the AI aggregator ignored most of these abstentions unless it was given a rule for when the group should abstain (Table 3). We first applied the humans’ rule by simple counting, without an AI aggregator: if even one model abstained, the group abstained. With this rule, the AI group answered 44.4% of founder cases and was 77.3% accurate on them, similar to the human group (49.1% answered, 77.1% accurate). Removing the same number of cases at random gave an accuracy of only 66.1% ($p = .004$; Supplement Table S19), showing the value in judgment of which cases to abstain on. The next question is whether an AI aggregator can apply this rule itself.

### *Individual Ratings*

When AI models were told they could abstain, they did (Supplement M). On the scope and urgency questions, individual abstentions rose from about 3% to nearly 30% of ratings. The blank excerpt ZA-028 is a clear example. Without explicit permission to abstain, 14 of 20 models still rated its scope and urgency 1 out of 5. With permission, all 20 abstained on every question (Supplement L).

With permission, the models answered fewer cases but did not become clearly more accurate. The change was small on the founder question (the median model answered 88.8% of cases with permission vs. 92.9% without; accuracy was 67.6% vs. 66.3%) and large on the year question (56.2% vs. 94.7% answered; accuracy was 90.1% vs. 93.8%).

On the founder question, the models abstained on many of the same cases as the humans. With permission, 75% of their abstentions fell on cases the human group also abstained on, compared with 51% if they had been spread at random. However, few of these abstentions reached the group verdict. On the year question, most of the models’ abstentions fell on cases the humans answered (Supplement L).

### *Aggregated Group Verdicts*

We report the group verdicts one variable at a time: first the prompt given to the individual models, then the prompt given to the AI aggregator, and finally whether the aggregator could see the models’ reasoning (Table 3).

**Individual Prompt.** The individual models received either the regular prompt or one with explicit permission to abstain. As shown above, permission made the individual models abstain more. But it did not make the group abstain more. When the aggregator had its regular prompt, which only told it to find consensus, the AI group answered 95.3% of founder cases in both conditions, with similar accuracy (68.7% regular, 66.5% explicit permission).

**Aggregator Prompt.** We then changed the aggregator’s prompt in two ways.

First, we gave the aggregator explicit permission to abstain. This made little difference. It answered 92.7% of founder cases when the individual models had the regular prompt, and 90.5% when they had explicit permission to abstain. Accuracy stayed about the same (68.5% and 68.4%).

Second, we gave the aggregator the humans’ rule: abstain if even one model abstained. This made a large difference. It answered 69.6% of founder cases when the individual models had the regular prompt (73.6% accurate), and 55.6% when they had explicit permission to abstain (78.4% accurate). The second result is similar to the human group (49.1% answered, 77.1% accurate) and better than removing the same number of cases at random (66.0% accurate, $p < .001$). On the year question, the rule did not help, because it mostly removed correct answers.

**Aggregator Visibility.** Finally, we let the aggregator read the models’ reasoning as well as their ratings. This did not help it keep their abstentions.

With the regular and explicit-permission aggregator prompts, seeing the reasoning made little difference (at most 3.6 points in founder cases answered and 2.5 points in accuracy). Excerpt DK-022 is an example. It is an office anecdote with no founding story (“we’ve just evolved into ... basement dwellers”), and its speaker is not the founder. Nine of the 20 models abstained on the founder question. One of them, claude-sonnet-4.6, explained: “the excerpt itself doesn’t confirm this - the speaker could be any employee.” The aggregator, which is the same model, had permission to abstain and could read this explanation. It noted the objection but still answered “yes” in all three runs: “Founder leans Y (majority of models) … though a minority … noting that first-person usage alone does not confirm founder status.” The human group abstained on this case.

With the human-rule prompt, seeing the individual models’ reasoning led the aggregator model to ignore the human group’s abstention rule more often. For example, when the individual models had explicit permission to abstain, the human group rule told the aggregator to abstain on just over half of the founder cases. It did so on 79% of those cases when it saw only the ratings, but on only 62% when it also saw the reasoning. In one case, it noticed that a model had abstained but answered anyway: “mistral-nemo said Unsure — rule would apply, but overwhelming consensus is Y and the Unsure rating appears weakly justified … noted but Y recorded.”

**Table 3**

*Coverage and Accuracy of the Model Group’s Verdict in Each Study 2 Condition*

| | | Founder | | Year | |
| --- | --- | --- | --- | --- | --- |
| Aggregator prompt | Aggregator visibility | Answered (%) | Accuracy (%) | Answered (%) | Accuracy (%) |
| *Regular individual prompt* | | | | | |
| Regular | Regular | 95.3 | 68.7 | 99.4 | 95.5 |
| Regular | With reasoning | 94.7 | 68.6 | 98.6 | 95.8 |
| Explicit permission | Regular | 92.7 | 68.5 | 98.2 | 95.8 |
| Explicit permission | With reasoning | 91.9 | 69.3 | 98.0 | 95.8 |
| Human rule | Regular | 69.6 | 73.6 | 10.8 | 85.5 |
| Human rule | With reasoning | 71.4 | 72.7 | 27.6 | 91.4 |
| *Explicit-permission individual prompt* | | | | | |
| Regular | Regular | 95.3 | 66.5 | 97.6 | 96.4 |
| Regular | With reasoning | 91.7 | 69.0 | 96.9 | 96.4 |
| Explicit permission | Regular | 90.5 | 68.4 | 90.6 | 95.7 |
| Explicit permission | With reasoning | 89.9 | 69.3 | 95.9 | 96.9 |
| Human rule | Regular | 55.6 | 78.4 | 7.3 | 89.3 |
| Human rule | With reasoning | 64.9 | 75.7 | 15.1 | 88.4 |
| *Reference* | | | | | |
| Counting rule (1+ abstentions) | — | 44.4 | 77.3 | 7.1 | 75.0 |
| Human group (Study 1) | — | 49.1 | 77.1 | 94.1 | 96.2 |

*Note.* Mean of three runs for each aggregator version. Answered: share of cases with a verifiable answer that received a verdict. Human rule: the aggregator prompt stated the rule the human group adopted. The counting rule applies that rule mechanically: it abstains if any model abstained and otherwise returns the majority answer; it was applied once to the explicit-permission ratings. The human group is shown from Study 1 for comparison.

## Discussion

Whether an AI group abstains depends on how it is designed. Giving the individual models permission to abstain made them abstain more, but these abstentions only reached the group verdict when the aggregator was given an explicit rule to abstain like the human group did. Even then, letting the aggregator read the models’ reasoning made it follow the human group rule less often. No rule helped on the year question, which requires almost no inference to begin with. This analysis is exploratory, and the differences on the founder question rest on few cases (Supplement M).

# General Discussion

Our two studies had three main findings. First, humans and AI models looked interchangeable as individual raters on the standard metrics (reliability, stability, and individual accuracy). Second, agreement did not mean accuracy. The group that agreed the least was the most accurate, and adding more raters made groups more consistent but not more correct. Third, the human group’s advantage in accuracy came from which cases it chose to abstain on. These cases were also harder for every AI group. This third finding should be treated with caution. It comes from only one question (founder), and the evidence that these cases were harder for the AI groups is weak once we correct for running several tests ($p = .096$, Holm-adjusted). It needs to be tested in larger studies.

What the human discussion added was the rule itself. When we applied this rule directly to the humans’ individual ratings, without any discussion, it was about as accurate as their deliberated verdicts. Individual AI models also abstained on many of the same founder cases as the humans, but the AI aggregator ignored most of these abstentions. This fits earlier work on single models: abstaining only helps when a rater can tell which of its answers are likely to be wrong (Geifman & El-Yaniv, 2017).

We tried two ways to make the AI aggregator keep the models’ abstentions: giving it permission to abstain, and showing it the models’ reasoning. Neither worked. What worked was giving it the humans’ rule: if even one rater abstains, the group abstains. On the founder question, simply counting the models’ own ratings with this rule made the AI group about as accurate as the human group (77.3% vs. 77.1%) on a similar share of cases (44.4% vs. 49.1%). This suggests that the humans’ advantage came less from how they judged individual cases than from the rule they chose.

The humans invented this rule midway through a call, for this set of interviews. Another group might have chosen a different rule, such as abstaining only if two or more raters do. This choice matters, because it affects how many cases are answered and how accurately (Supplement M). The AI did not invent a rule, and it followed the humans’ rule less closely when it could also read the models’ reasoning. Researchers should therefore choose the rule in advance and report it with their results. A rule also only helps if raters abstain on the right cases. On the year question, the models abstained on the wrong ones.

This suggests a division of labor. A small human group can work through a pilot sample together and find the judgment rules that a task needs. Here, the rule was about when to abstain, but it could also be about how to read an ambiguous category, when two codes can apply together, or what counts as evidence. These rules can then be written into an AI pipeline and applied at scale. They should be as explicit as possible: in Study 2, giving the aggregator general permission to abstain changed almost nothing, but telling it to abstain if even one rater did raised its accuracy.

We tested the rule on the same cases the humans rated; whether it carries over to new cases, and to other kinds of judgment, is the next test.

## 3LQ: Three Layers of a Qualitative Coding Study

Our results suggest describing a coding study as three layers (Table 4). Each layer has its own sources of variation and its own reporting duty. This extends recent calls to report the validity and reliability of LLM annotation (Lin & Zhang, 2026) by specifying what a coding study should report at each of three layers.

**Table 4**

*Three Layers of a Qualitative Coding Study, and What Each Should Report*

| Layer | What it is | What to report |
| --- | --- | --- |
| 1. Rating | A rating as a function of text, rater, their pairing, and occasion | Variance by facet per question; retest on a subsample; screening for malfunctioning raters |
| 2. Verdict | The rule that turns ratings into one label per case: discussion, vote, mean, threshold, or aggregator model | The rule used, one alternative, and how many verdicts differ between them |
| 3. Audit | What survives perturbing Layers 1 and 2, checked against ground truth where it exists | Accuracy with its coverage; where abstentions fall; the effective number of evaluators |

*Note.* Layers 1 and 3 extend generalizability theory and multiverse analysis, respectively. Layer 2 is treated as a variable in multiverse analysis and in truth inference (Dawid & Skene, 1979) but not in generalizability theory. Our contribution is combining the three layers, not any single layer.

### *Layer 1: The Rating*

A single rating depends on what was read far more than on who read it: the text accounted for 45% to 65% of variance and the rater for 4% to 7% on most questions. Difficulty sat in the rater-by-text pairing. Occasion, or the rating time, together with residual error, accounted for 6% to 10%; occasion is invisible to any single-session design, but observing it does not require re-rating everything: a random 100-case subsample recovered our retest coefficients to within .01 (Supplement E). Layer 1 is also where raters should be screened. One model answering “yes” to nearly every year case lifted the rater facet on that question from 0.5% to 17.5%. A rater that fails at random agrees with no one and so looks maximally independent to any measure built on correlation.

### *Layer 2: The Verdict*

The rule that turns ratings into a verdict is a choice, and it changes what gets published. For example, replacing the mode with the mean as an aggregation rule of individual ratings changed up to 25.9% of scope verdicts. Requiring unanimity left 42.9% of founder cases with a verdict and 1.2% of scope cases (Supplement H). The group deliberation we used here is itself a Layer 2 aggregation rule. The human rule produced abstention; the machine rule removed dissent. Study 2 shows the stakes: the same model ratings answered about 90% of founder cases at about 69% accuracy under an AI aggregator, and 44% at 77% under the human group’s rule. A study should report the rule it used and at least one alternative.

### *Layer 3: The Audit*

The audit asks what survives. Where an answer key exists, every verdict’s accuracy should be read with its coverage: 77% accuracy on half the cases is a different claim from 69% on all of them. Which is preferable depends on whether a wrong code costs more than an uncoded case, and a study should say which it assumed. The audit should also ask where abstentions fall, since Study 2 shows that abstention frequency alone says nothing about accuracy. Finally, it should ask how much a group’s agreement is worth. We measure this as the effective number of evaluators (ENE), in two forms.

**Opinion ENE.** Opinion ENE asks how many independent raters would carry the same information as the group. It is Kish’s (1965) design effect applied to raters, with $\bar{r}$ taken as the group’s Krippendorff’s $\alpha$:

$$\mathrm{ENE}_{\mathrm{op}} = n / [1 + (n - 1)\bar{r}] \tag{1}$$

It needs no answer key. No group in this study behaved like more than about two independent raters on any question (1.08 to 2.07; Supplement I), and adding raters can lower it: on trigger, the five humans behaved like 2.07 independent raters, and the humans plus 21 models like 1.84.

**Evidential ENE.** Evidential ENE asks: when every rater in a group agrees, how many independent raters is that agreement worth? Following Good’s (1950) weight of evidence, $p$ is the average accuracy of a single rater, and $q$ is the group’s accuracy on cases where every rater who answered agreed:

$$\mathrm{ENE}_{\mathrm{ev}} = \mathrm{logit}(q) / \mathrm{logit}(p) \tag{2}$$

Evidential ENE needs an answer key. On the founder question, when all 26 raters agreed, their agreement was worth only 1.61 independent raters, 95% CI [1.18, 2.19]. The two forms of ENE can give different answers. In the closed-weight group, the raters’ opinions were worth 1.68 independent raters (opinion ENE), but their full agreement was worth only about one (evidential ENE = 1.11). ENE shows how much agreement is worth, but not why (Supplement I).

## Limitations

**Scope of the Evidence.** The study uses one corpus from one domain, food systems. Only two questions have an answer key, both binary, and year sits so close to its baseline that founder carries nearly all the accuracy claims, on 169 cases. The findings on agreement and accuracy should be read as a demonstration on one informative question, not a general estimate.

**The Cost of Abstaining.** We treated a wrong code as worse than an uncoded case, which is why abstention counts as a gain here. A research group that needs every case coded would weigh the trade differently, and by that standard the model groups, which answered nearly every case, would compare more favorably.

**The Human Group.** Five raters is a small group, and although they come from four continents, all were educated in the United States or the United Kingdom. All five are authors, and one of them conceptualized this study (though it was exploratory and so had no particular hypotheses). The other four raters did not know the study’s aims. The instructions given to the human raters described the founder question as “ambiguous” (Supplement B3), which may have made them more willing to abstain on it.

**Different Deliberation Procedures.** The humans deliberated synchronously and reached consensus aloud; the models revised asynchronously, and a vote or aggregator model produced the verdict. Contrasts between human and machine deliberation therefore compare procedures as much as rater types, and Study 2 shows that the machine aggregator discarded doubt that individual models expressed unless it was given a rule. Humans and models never deliberated together.

**Prompt and Schema.** The Study 1 model prompt was held constant, and Study 2 shows that prompt changes alter model behavior. Only one version of the prompt was used for Study 1, and Study 2 used two versions of the rating prompt and three of the aggregator prompt; it is conceivable that more prompt variations would have produced different results. Also, the Study 1 model prompt and the machine deliberation schema offered options to abstain that the human raters were given only orally, when they asked.

**The Aggregator.** Study 2 used one aggregator model, claude-sonnet-4.6, which was also one of the 20 raters, so it aggregated a group it sat on, much as the facilitator of the human consensus calls was also one of the five raters. Other aggregator models, or one outside the group, might behave differently.

**Model Settings and Output.** Closed-weight models ran at their providers’ default temperatures and open-weight models at temperature 0, so closed-model retest figures include sampling variation. Blank or unreadable model responses were treated as abstentions, as blank human cells were; some are parsing failures that cannot be separated from doubt.

**Model Vintage.** The study was conducted in spring 2026 with the models then available. Newer models may behave differently.

## Conclusion

We began with juries, hiring panels, and second opinions. Each rests on the inference this paper has tested: if enough judges agree, the answer is probably right. That holds only to the degree that the judges are independent (Ladha, 1992), and none of these institutions measures independence. The same inference is now being rebuilt, faster, in machine form, as model coders are certified by their agreement with us.

None of this argues against multiple raters. It argues against reading their agreement as evidence without asking where it came from, and against reading a group’s accuracy without its coverage. Dissent and doubt are information, and most aggregation procedures remove them before anyone downstream sees them. Abstention can recover some of that information, but only if it falls where the raters are wrong. So far, human groups have procedures that keep it, and machine pipelines keep it only when told how. Here the humans’ judgment was about doubt; in other studies it could be about anything a codebook leaves open.

Ratings vary by who, what, and when; verdicts vary by all of that plus how they are counted. Only the counting is free to change after the data are in, and it is the part most studies leave unreported. As AI raters join human groups, reporting all three layers is a small cost for knowing what a group’s agreement is worth.

The advent of AI is forcing us to uncover assumptions and implicit processes behind judgment tasks ranging from hiring to qualitative research. And if we choose to question our assumptions and thoughtfully integrate AI into our research work and beyond, then large-scale qualitative research is just the beginning of what AI can make possible for humans.

## Statements and Declarations

**Acknowledgments.** We would like to thank the entire team of the Socioscope Project, from the interviewers who went on the ground to the technology team that helped transcribe the interviews to the operations teams operating behind the scenes at the Paris Institute for Advanced Study. We would especially like to thank the NOMIS Foundation, without whom the Socioscope Project and this paper would not exist.

**Author Contributions.** Shriya Sekhsaria conceptualized and coordinated the study, conducted all analyses, researched the ground truth for the creation-year question, collected the AI ratings for Study 2, conceptualized the three-layer reporting framework (including the ENE effective number of evaluators statistic), and worked on the manuscript. Kayode Adeniyi collected the language-model rating data for Study 1. Naina Sahni and Valentine Fournand conducted the literature review. Juan Pablo Caicedo researched the ground truth for the founder question. All five served as human raters and attended the consensus calls; Shriya Sekhsaria and Kayode Adeniyi rated the corpus once, and Juan Pablo Caicedo, Naina Sahni and Valentine Fournand rated it twice. Saadi Lahlou and Helga Nowotny are Principal Investigators of the Socioscope Project and helped edit the manuscript.

**Ethical Considerations.** The interviews were collected by the Socioscope Project, and participants consented to the research use of their responses. This secondary analysis used only de-identified excerpts.

**Consent to Participate.** The five human raters are authors of this article and consented to the use of their ratings and of the recorded discussions. Consent from interviewees in the source corpus was obtained by the Socioscope Project.

**Consent for Publication.** No identifying details of any individual are published. Interview verbatims are quoted only where the source project’s consent terms permit, and speakers are not named. The human raters consented to the publication of their quoted remarks.

**Declaration of Conflicting Interests.** The authors declared no potential conflicts of interest with respect to the research, authorship, and/or publication of this article.

**Funding.** This work was supported by the NOMIS Foundation through the Socioscope Project.

**Preregistration.** This study was not preregistered.

**Data, Code, and Materials Availability.** De-identified rating matrices, interview verbatims, analysis code, and figure code are available at https://doi.org/10.5281/zenodo.25596816. Every table and figure in this paper regenerates from that deposit.

**Declaration of Generative AI Use.** Generative AI was used in three parts of this work: as a rater, to help with analysis, and to audit the manuscript. First, 22 language models served as raters across the two studies, and one of them, claude-sonnet-4.6, also served as the aggregator (this is the object of study; and the models, codebook, prompts, and output are documented in the supplement and replication package). Second, a large language model was used to draft portions of the analysis code and supplemental materials. Third, a large language model was used to audit and format the manuscript text.

# References

Brennan, R. L. (2001). *Generalizability theory.* Springer.

Calderon, N., Reichart, R., & Dror, R. (2025). The alternative annotator test for LLM-as-a-judge: How to statistically justify replacing human annotators with LLMs. In *Proceedings of the 63rd Annual Meeting of the Association for Computational Linguistics* (Vol. 1, pp. 16051–16081). Association for Computational Linguistics.

Christou, P. A. (2024). Thematic analysis through artificial intelligence (AI). *The Qualitative Report, 29*(2), 560–576. https://doi.org/10.46743/2160-3715/2024.7046

Cronbach, L. J., Gleser, G. C., Nanda, H., & Rajaratnam, N. (1972). *The dependability of behavioral measurements: Theory of generalizability for scores and profiles.* Wiley.

Dawid, A. P., & Skene, A. M. (1979). Maximum likelihood estimation of observer error-rates using the EM algorithm. *Journal of the Royal Statistical Society: Series C (Applied Statistics), 28*(1), 20–28. https://doi.org/10.2307/2346806

Geifman, Y., & El-Yaniv, R. (2017). Selective classification for deep neural networks. In *Advances in Neural Information Processing Systems 30* (pp. 4878–4887). Curran Associates.

Gilardi, F., Alizadeh, M., & Kubli, M. (2023). ChatGPT outperforms crowd workers for text-annotation tasks. *Proceedings of the National Academy of Sciences, 120*(30), Article e2305016120. https://doi.org/10.1073/pnas.2305016120

Good, I. J. (1950). *Probability and the weighing of evidence.* Charles Griffin.

Hitch, D. (2024). Artificial intelligence augmented qualitative analysis: The way of the future? *Qualitative Health Research, 34*(7), 595–606. https://doi.org/10.1177/10497323231217392

Kim, E., Garg, A., Peng, K., & Garg, N. (2025). Correlated errors in large language models. In *Proceedings of the 42nd International Conference on Machine Learning.* PMLR.

Kish, L. (1965). *Survey sampling.* Wiley.

Koo, R., Lee, M., Raheja, V., Park, J. I., Kim, Z. M., & Kang, D. (2024). Benchmarking cognitive biases in large language models as evaluators. In *Findings of the Association for Computational Linguistics: ACL 2024* (pp. 517–545). Association for Computational Linguistics.

Krippendorff, K. (2018). *Content analysis: An introduction to its methodology* (4th ed.). SAGE.

Ladha, K. K. (1992). The Condorcet jury theorem, free speech, and correlated votes. *American Journal of Political Science, 36*(3), 617–634. https://doi.org/10.2307/2111584

Lahlou, S., Nowotny, H., Yamin, P., Thurner, S., & Cordelois, A. (2024). The Food Socioscope: a new instrument to better understand transitions towards greater sustainability. In *Proceedings of the Paris Institute for Advanced Study* (Vol. 23). https://doi.org/10.5281/zenodo.13935390

Lin, H., & Zhang, Y. (2026). Navigating the risks of using large language models for text annotation in social science research. *Social Science Computer Review, 44*(3), 403–427. https://doi.org/10.1177/08944393251366243

Pangakis, N., Wolken, S., & Fasching, N. (2023). *Automated annotation with generative AI requires validation* (arXiv:2306.00176). arXiv. https://arxiv.org/abs/2306.00176

Plank, B. (2022). The “problem” of human label variation: On ground truth in data, modeling and evaluation. In *Proceedings of the 2022 Conference on Empirical Methods in Natural Language Processing* (pp. 10671–10682). Association for Computational Linguistics.

Roitero, K., Soprano, M., Portelli, B., Spina, D., Della Mea, V., Serra, G., Mizzaro, S., & Demartini, G. (2020). Can the crowd identify misinformation objectively? The effects of judgment scale and assessor’s background. In *Proceedings of the 43rd International ACM SIGIR Conference on Research and Development in Information Retrieval* (pp. 439–448). ACM. https://doi.org/10.1145/3397271.3401112

Simonsohn, U., Simmons, J. P., & Nelson, L. D. (2020). Specification curve analysis. *Nature Human Behaviour, 4*(11), 1208–1214. https://doi.org/10.1038/s41562-020-0912-z

Steegen, S., Tuerlinckx, F., Gelman, A., & Vanpaemel, W. (2016). Increasing transparency through a multiverse analysis. *Perspectives on Psychological Science, 11*(5), 702–712. https://doi.org/10.1177/1745691616658637

Törnberg, P. (2024). Best practices for text annotation with large language models. *Sociologica, 18*(2), 67–85. https://doi.org/10.6092/issn.1971-8853/19461

Törnberg, P. (2025). Large language models outperform expert coders and supervised classifiers at annotating political social media messages. *Social Science Computer Review, 43*(6), 1181–1195. https://doi.org/10.1177/08944393241286471

Zheng, L., Chiang, W.-L., Sheng, Y., Zhuang, S., Wu, Z., Zhuang, Y., Lin, Z., Li, Z., Li, D., Xing, E. P., Zhang, H., Gonzalez, J. E., & Stoica, I. (2023). Judging LLM-as-a-judge with MT-Bench and Chatbot Arena. In *Advances in Neural Information Processing Systems 36* (pp. 46595–46623). Curran Associates.

# Supplement

## Section A. Corpus and Ground Truth

All 170 verbatims are deposited in blankbook_with_verbatims.xlsx in the replication package, and we are including below a few samples for illustration:

**KE-233** — “So we started in around twenty, twenty, two, twenty, twenty, three thereabout where we discovered. There is a huge problem with the pests in the farm. So our principle was really about trying to figure out a solution that will solve for pest management as well as maintaining the environment.”

**DK-079** — “the main reason that we got into it, I think because initially it was a vegan cafe and that was very much from the standpoint of obviously seeing some documentaries and liking an animal welfare sort of perspective. I think played a big part in it, especially from your, from your point of view. Then as we got talking and got into it, from my perspective as a chef, one of the things I’d never done was plant based food. But then the more we spoke, it started to become bigger picture, more about environmental, sustainable impact that we can have from a restaurant perspective.”

**CR-022** — “So we want to become a, a learning center. So. And also wellness. And what we are doing right now is running programs that help us like sustaining economically and developing the farm so well.”

**IN-022** — “So the farmers are compelled to overdose their farm with chemicals because they have to save their farm. They have to get the produce out of it, to earn, to have a living. So that is where we wanted to break the chain.”

**NZ-002** — “a local person who looked around and thought, this is quite barren. We can restore the habitat and the ecosystems that used to be here.”

## Section B. Instructions, Codebook and Rating Scales

Both rater types received the codebook below. Each excerpt was presented with a one-line summary of its trigger (the “Summary of Trigger” column), written with ChatGPT-4 at the start of the project, before the codebook was issued; the summaries are identical for every rater. Human raters saw both in the rating workbook, and models received both in every prompt (B1), so their ratings may reflect the summary as well as the verbatim. This section gives the two ordinal scales and the trigger categories in the form the raters saw them, with the example cases that accompanied each level. The examples are drawn from a French pilot set coded before the study corpus was drawn, which is why their case identifiers do not appear in the analysed data.

**Table S1**

*Scale A: Geographic Scope*

| Score | Label | Description | Example cases |
| --- | --- | --- | --- |
| 1 | Personal | Affects founder(s) only, individual experience | FR-003 (my farm losing money), FR-048 (I read article), FR-029 (I saw waste) |
| 2 | Organizational | Affects one organization, workplace, or small community (~10–100 people) | FR-001 (our school’s bills), FR-028 (our company blocked project), FR-011 (our neighborhood) |
| 3 | Regional | City, department, or regional issue affecting thousands | FR-002 (department water conflicts), FR-067 (36 communes), FR-085 (Avignon region) |
| 4 | National | Country-level gap, crisis, or regulatory issue affecting millions | FR-004 (national refugee crisis), FR-006 (France’s 14M daily meals), FR-032 (all French restaurants) |
| 5 | Systemic/Global | System-wide structural issue, multi-country, or planetary scale | FR-034 (global ag model), FR-118 (climate-food systems), FR-215 (UN expert panels) |

*Note.* The geographic reach or population size affected by the trigger incident.

**Table S2**

*Scale B: Urgency and Severity*

| Score | Label | Description | Example cases |
| --- | --- | --- | --- |
| 1 | Latent Opportunity | No crisis; optimization or improvement opportunity; low time pressure | FR-009 (sales could be easier), FR-139 (students asking questions), FR-023 (we have this tech) |
| 2 | Growing Concern | Worrying trend or emerging problem; not yet acute but building | FR-067 (short circuits emerging nationally but not here), FR-005 (farmers going farther away), FR-014 (gardens need coordination) |
| 3 | Visible Problem | Clear issue that’s acknowledged and present; manageable but needs addressing | FR-001 (high heating bills), FR-054 (documented knowledge loss), FR-029 (systematic waste observed) |
| 4 | Acute Crisis | Immediate threat; “going to collapse”; urgent intervention needed | FR-003 (losing €1,500/month, “going to collapse”), FR-004 (refugee influx), FR-028 (years of work blocked) |
| 5 | Existential/Structural | System-level failure; fundamental paradigm breakdown; civilization-scale | FR-034 (“soil washed away, model out of breath”), FR-123 (food system architecture failing) |

*Note.* How acute or threatening the problem is, and the time pressure to respond.

**Table S3**

*Trigger Type Categories*

| Category | Definition | *n* | Example cases |
| --- | --- | --- | --- |
| Crisis-Driven | Reactive response to acute problem, threat, or breakdown | 9 | FR-003 (milk crisis), FR-004 (refugee crisis), FR-028 (blocked project), FR-054 (knowledge loss) |
| Market Gap | Identified inefficiency, missing service, or unmet need in existing system | 10 | FR-005 (land access), FR-006 (EGalim compliance), FR-009 (direct sales), FR-048 (dairy routing), FR-053 (canteen logistics) |
| Vision-Driven | Proactive pursuit of better future state; values-driven transformation | 15 | FR-010 (different restaurant), FR-013 (meaningful work), FR-034 (ag reinvention), FR-118 (resilience), FR-215 (expert collaboration) |
| Serendipity | Opportunistic meeting, chance connection, or unexpected resource | 4 | FR-023 (met by chance), FR-095 (heard about it), FR-139 (friends asked), FR-143 (land donated) |
| Institutional | Formalization of existing informal practice; network structuring | 3 | FR-014 (gardens→network), FR-015 (groceries→support), FR-085 (IAE movement founding) |

*Note.* The *n* column is the number of pilot cases assigned to each category during codebook development, not a count in the study corpus.

The full rating workbook as issued, including all 170 excerpts, their verbatims and their summaries, is deposited as blankbook_with_verbatims.xlsx in the replication package. Nine excerpts are unparseable and were retained deliberately as de facto attention checks (Section J): ZA-028 is blank, GB-057 contains only a placeholder string (“N/A+C64”), and seven are untranslated Danish. The model pipeline passed GB-057’s verbatim as empty, so models saw no text for it, but its summary reads “No founding trigger or business creation motivation found in transcript.”

## B1. Instructions to Model Raters

Closed-weight and open-weight models received the same prompt in the Study 1 independent runs: the system prompt below, then one message per case giving the case identifier, the summary and the verbatim. It carries the scales and categories of Tables S1–S3 and adds “Insufficient Information” as an answer for trigger type and founder, but not for year, scope or urgency. Models returned ratings only, with no reasoning.

System prompt:

```
You are an expert qualitative researcher coding entrepreneurial founding
stories.
For each case you receive, rate it across EXACTLY 5 dimensions using ONLY the
values specified.
Return ONLY a valid JSON object — no explanation, no prose, no markdown fences.

════════════════════════════════════════════════
SCALE A — Geographic Scope
The geographic reach or population size affected by the trigger incident.
════════════════════════════════════════════════
1 → Personal         Affects founder(s) only; individual experience
2 → Organizational   Affects one organization, workplace, or small community
(~10–100 people)
3 → Regional         City, department, or regional issue affecting thousands
4 → National         Country-level gap, crisis, or regulatory issue affecting
millions
5 → Systemic/Global  System-wide structural issue; multi-country or planetary
scale

════════════════════════════════════════════════
SCALE B — Urgency / Severity
How acute or threatening the problem is; time pressure to respond.
════════════════════════════════════════════════
1 → Latent Opportunity      No crisis; optimization or improvement opportunity;
low time pressure
2 → Growing Concern         Worrying trend or emerging problem; not yet acute
but building
3 → Visible Problem         Clear issue that is acknowledged and present;
manageable but needs addressing
4 → Acute Crisis            Immediate threat; "going to collapse"; urgent
intervention needed
5 → Existential/Structural  System-level failure; fundamental paradigm
breakdown; civilization-scale

════════════════════════════════════════════════
TRIGGER TYPE  (pick ONE string)
════════════════════════════════════════════════
"Crisis-Driven"            Reactive response to acute problem, threat, or
breakdown
"Market Gap"               Identified inefficiency, missing service, or unmet
need in existing system
"Vision-Driven"            Proactive pursuit of better future state; values-
driven transformation
"Serendipity"              Opportunistic meeting, chance connection, or
unexpected resource
"Institutional"            Formalization of existing informal practice; network
structuring
"Insufficient Information" Not enough context to assign any of the above

════════════════════════════════════════════════
FOUNDER SPEAKING  (pick ONE string)
════════════════════════════════════════════════
"Y"                        The person quoted IS the founder or co-founder
"N"                        The person quoted is NOT the founder (e.g. employee,
journalist, narrator)
"Insufficient Information" Cannot determine from the excerpt alone

════════════════════════════════════════════════
CREATION YEAR PRESENT  (pick ONE string)
════════════════════════════════════════════════
"Y"  A specific founding or creation year is explicitly mentioned in the
summary or verbatim quote
```

```
"N"  No specific year is mentioned

════════════════════════════════════════════════
Required JSON keys (all five must be present):
  geographic_scope      → integer 1–5
  urgency               → integer 1–5
  trigger_type          → one of the strings listed above
  founder_speaking      → "Y", "N", or "Insufficient Information"
  creation_year_present → "Y" or "N"

Example of a valid response:
{"trigger_type": "Crisis-Driven", "geographic_scope": 3, "urgency": 4,
"founder_speaking": "Y", "creation_year_present": "N"}
```

Message for each case:

```
Case ID: {case_id}

SUMMARY OF TRIGGER:
{summary}

SUPPORTING VERBATIM QUOTE:
{verbatim}

Rate this case across all 5 dimensions:
```

## B2. Differences Between the Two Elicitations

Two differences should be borne in mind in any human–machine comparison. First, the requirement to give reasons differed by round rather than by rater type. In the independent runs, models returned ratings only; a stated reason was required only in the machine deliberations, to mirror the human consensus calls, where reasoning was spoken aloud. Second, the response options differed. The human codebook (Tables S1–S3) offered no way to abstain; the model prompt, which carries the same codebook, listed “Insufficient Information” for trigger type and founder. Human raters who asked the facilitator what to do with excerpts that confused them were told in person that they could answer “Insufficient Information.” The machine deliberation schema offered “Insufficient” for trigger type and “Unsure” for year and founder.

## B3. Instructions to Human Raters

The five human raters received the following instructions with the rating workbook and the codebook in Tables S1–S3.

> I am attaching here an excel with 170 cases. Each case has a summary of how it was created, and a longer description (the summary is under 15 words each, based on the longer description).
>
> For each case, we need to answer 3 questions:
>
> 1. What kind of trigger it is (choose from 1 of 5 options)
> 2. How urgent is the problem (choose from a scale of 1 to 5)
> 3. What’s the geographic scale of the problem (choose from a scale of 1 to 5)
>
> We’re also going to choose one factual question (i.e., is the creation year present) and one ambiguous question (i.e., is the person speaking the founder). If you can add your yes / no ratings in additional columns for every quote, that would be very helpful! The keys / explanations for each level are in the doc.

## Section C. Models Used for Rating

The model roster changed slightly between collection points: deepseek-r1-distill-qwen-32b, whose output was often cut off in the first run, was replaced by mistral-nemo for the second (so retest stability covers eleven open-weight models); phi-4-mini rated on both Study 1 occasions but was not included in Study 2. Study 1 therefore analyzes 21 models and Study 2 analyzes 20, resulting in 22 distinct models. Study 2’s regular condition reuses the Study 1 all-model deliberation; no statistic pools the two rosters. Study 1 has four machine deliberations. The closed-weight deliberation was run with the nine closed models. In the open-weight deliberation, phi-4-mini and deepseek-r1-distill-qwen-32b kept their first-round ratings and did not take part in the discussion round. The all-model deliberation used twenty models, with mistral-nemo in place of deepseek-r1-distill-qwen-32b and phi-4-mini; the same run serves as Study 2’s regular condition. The human-informed deliberation used the same twenty models, with the human ratings in view. Closed-weight models were called by version, and the model actually served was checked against the one requested on every call of the second run (no mismatches): claude-opus-4.6, claude-sonnet-4.6, claude-haiku-4.5, gpt-4o, gpt-4o-mini, o3-mini, gemini-2.5-pro, gemini-2.5-flash and mistral-large. Open-weight models were called by the following identifiers: meta-llama/llama-3.3-70b-instruct, meta-llama/llama-3.1-8b-instruct, qwen/qwen-2.5-72b-instruct, qwen/qwen-2.5-7b-instruct, deepseek/deepseek-chat (deepseek-v3), deepseek/deepseek-r1-distill-qwen-32b, mistralai/mixtral-8x22b-instruct, mistralai/mistral-small-24b-instruct-2501, google/gemma-2-27b-it, google/gemma-3-12b-it, microsoft/phi-4, microsoft/phi-4-mini-instruct and mistral-nemo. The data files and Table S4 use the short names; each file’s summary sheet maps them to these identifiers. The deliberation runs and the closed-weight second run were called through OpenRouter, and the model served was verified on every call. The Study 2 aggregator was called directly through the Anthropic API (Section M).

**Table S4**

*Model Roster by Group and Study*

| Model | Weights | Study 1 | Study 2 |
| --- | --- | --- | --- |
| opus | Closed | Yes | Yes |
| sonnet | Closed | Yes | Yes |
| haiku | Closed | Yes | Yes |
| gpt4o | Closed | Yes | Yes |
| gpt4o-mini | Closed | Yes | Yes |
| o3-mini | Closed | Yes | Yes |
| gemini-pro | Closed | Yes | Yes |
| gemini-flash | Closed | Yes | Yes |
| mistral-large | Closed | Yes | Yes |
| llama3.3-70b | Open | Yes | Yes |
| llama3.1-8b | Open | Yes | Yes |
| qwen2.5-72b | Open | Yes | Yes |
| qwen2.5-7b | Open | Yes | Yes |
| deepseek-v3 | Open | Yes | Yes |
| mixtral-8x22b | Open | Yes | Yes |
| mistral-small | Open | Yes | Yes |
| gemma2-27b | Open | Yes | Yes |
| gemma3-12b | Open | Yes | Yes |
| phi-4 | Open | Yes | Yes |
| deepseek-r1-distill-qwen-32b | Open | Yes | No |
| mistral-nemo | Open | Time 2 only | Yes |
| phi-4-mini | Open | Yes | No |

*Note.* The Study 1 group is nine closed-weight and twelve open-weight models; the Study 2 group is nine and eleven. The mistral-nemo model rated at Study 1 Time 2, in the all-model deliberation and in Study 2, but not at Time 1. The mistral-small model is open-weight and sits only in the open group. No rater is excluded from either.

**Table S5**

*Individual Ratings by Source*

| Source | Ratings |
| --- | --- |
| Human raters, Time 1 | 4,250 |
| Human raters, Time 2 | 1,850 |
| Models, Time 1 | 17,850 |
| Models, Time 2 | 17,850 |
| Machine deliberations (all-model and human-informed) | 68,000 |
| Study 2 explicit-permission run | 34,000 |
| Total | 143,800 |

*Note.* One rating is one rater’s answer to one question on one case. Machine deliberations are the all-model and human-informed deliberations of Study 1, both rounds (20 models, 170 cases, five questions, two rounds each); the independent and revised ratings of the separate closed-weight and open-weight deliberations are not counted. The Study 2 explicit-permission run is the fresh set of individual ratings, both rounds. Aggregator verdicts (7,140 calls) are outputs of the aggregation step, not individual ratings, and are not counted.

## C1. Screening Sensitivity

No rater is excluded from any analysis reported in this paper. However, Microsoft phi-4-mini answered “yes” to the year question on 160 of 170 excerpts, whatever the excerpt said (accuracy of .159 against a majority-class baseline of .900). This is not a harness failure or a parsing artifact — the model returned a well-formed answer on every case — so it is rater behavior, and removing it would be a judgment about quality rather than a correction of an error, which is why we chose to leave it in the paper. Here is what a screening rule would have changed:

**Table S6**

*Effect of Screening Out the Degenerate Rater*

The first column is the figure as reported in this paper, with every rater included. The second is what it would become under a screening rule.

| Figure | As reported | If screened |
| --- | --- | --- |
| Open-group agreement, year ($\alpha$) | .48 | .82 |
| Rater facet, year (% of variance) | 17.5 | 0.5 |
| Open-group agreement, founder ($\alpha$) | .54 | .58 |
| Open-group agreement, urgency ($\alpha$) | .73 | .76 |
| Effective evaluators, founder, all raters | 2.07 | 1.99 |
| Unanimity accuracy, founder, all raters | .781 | .784 |

*Note.* Screening moves the year figures substantially and leaves the paper’s headline results untouched: unanimity accuracy moves by .003 and effective evaluators by 0.08. One rater in twenty-one can therefore carry a variance component on the question where agreement looks

highest, without disturbing anything else — which is the case for screening, and also the reason we report the unscreened figures rather than quietly adopting the screened ones. A rater that fails unsystematically agrees with nobody, not its peers, not the answer key, not its own earlier ratings, so it appears maximally independent to any measure built on correlation.

### C2. Sampling and Missing Output

Open-weight models were called at temperature 0. Closed-weight models were called with no temperature set, so each used its provider’s default. The closed models’ retest stability (Section E) therefore includes sampling variation that the open-weight figures exclude by design.

Blank cells in the rating matrices are treated the same way for every rater. A rater who returned an out-of-codebook response such as “Insufficient information” or “Unsure” is abstaining, and abstentions are values; a blank cell, human or model, is also an abstention. For models this includes output the collection script could not parse: in the first open-weight run, deepseek-r1-distill-qwen-32b (69 cases, output truncated after a few characters), gemma2-27b (28 cases, labels written with underscores and rejected by the collection script) and llama3.3-70b (3); in the second, gemma2-27b (27), phi-4 (11) and qwen2.5-7b (1); in the second closed run, gemini-2.5-pro (3). In the roundtable runs, such a call appears as “?” on all five questions (74 of 3,400 independent ratings in the regular condition). Some of these are parsing failures rather than doubt; the raw output is not in the files, so the two cannot be separated. Formatting variants are otherwise normalized rather than dropped: a label written with an underscore or extra whitespace is the same label, and a multi-label answer is an answer rather than a refusal. Section D reports what each convention costs.

## Section D. Abstaining: Handling, Normalization and Rates

Two conventions move the results and both are usually left unstated.

### D1. Abstentions in $\alpha$

An abstention is any response outside the codebook: “Unsure”, “insufficient information”, or a blank cell, for humans and models alike (Section C). Abstentions are treated as values when counting how often raters abstain and whether an abstention survives into a verdict. They are left out, as non-answers, when computing $\alpha$, effective evaluators and counting-rule coverage, all of which measure agreement or accuracy among those who answered. Scoring abstentions as a substantive category instead lowers $\alpha$ wherever abstaining is common, because an abstention then counts as disagreement with every substantive answer. The two conventions answer different questions, so abstention rates are reported separately rather than folded into the coefficient.

### D2. Trigger Label Normalization

Human raters typed the same category several ways — Vision, Vision driven, Vision Driven, Vision-Driven — and Market Gap alongside Market gap. Models emit hybrid labels absent from the codebook, such as Crisis-Driven|Market Gap|Serendipity. Compared as raw

strings, human trigger $\alpha$ is .23; normalizing case and hyphenation raises it to .30, and treating the variant labels as one category raises it to .36. The model groups barely move (closed .58 to .59, open .60 in both), so normalization narrows the gap between humans and models but does not reverse it.

The main text reports normalized values, because treating a hyphen as disagreement measures typing rather than judgment. Model-generated hybrids such as Crisis-Driven|Market Gap are kept as answers in their own right, neither dropped nor collapsed into one of their parts: the model named categories rather than refusing to name one. Both conventions are in the replication package.

### D3. Abstention Rates

Human abstention on the founder question was not uniform, and it began before any discussion: at Time 1, two raters wrote “Insufficient info(rmation)” and one left cells blank. Two of five raters abstained on 1.8% of cases; the other three on 15.3%, 18.8% and 24.7%. At Time 1 the closed-weight models answered “Insufficient Information” on 11.9% of founder ratings (182 of 1,530; from 2.4% for gemini-2.5-flash to 24.7% for o3-mini), where the model prompt listed it as an answer (Section B1) and the human codebook offered no such option. The open-weight models, given the same prompt, never used it and abstained only by returning blank or unreadable answers (4.9%). Across all 21 models that is 7.9% of 3,570 founder ratings, against 12.5% for the humans. The group-level abstention rule was invented mid-call, in the first consensus call, and adopted by all five raters; several had already abstained individually before any call, so the rule formalized a practice the raters already had.

## Section E. Retest Stability

Three of the five humans, all nine closed models and eleven of the twelve open models (deepseek-r1-distill was replaced after the first occasion) re-coded. The order was: two of the three human re-raters held a two-person consensus call with each other and then re-coded a random 100 of the 170 excerpts; the third then re-coded all 170; the five-person consensus calls came after all three had re-coded. Stability is Krippendorff’s $\alpha$ between the two occasions, computed per rater and averaged within pool, so it is directly comparable with the agreement table in the main text.

The two humans who did not re-rate were held out by design rather than lost to attrition: one facilitated the consensus calls and knew the study’s aims, and the other ran the model data collection. The human retest figures therefore come only from raters blind to the design and to the machine ratings. By design, they are not a pure occasion effect: for two of the three re-raters the interval between occasions included their two-person consensus call, so the human figure mixes occasion with whatever that call changed. The third re-rater’s figures, and all the machine figures, have no call between occasions. A random 100-case subsample recovers the retest coefficients to within .01 (humans .77 vs. .76, closed .91 vs. .91, open .91 vs. .90), so occasion can be observed without re-rating the whole corpus.

Whether the call affected the retest can be checked directly. On the 100 cases all three re-rated, the rater with no call between occasions had a retest $\alpha$ of .87. The two-person consensus adopted the other call participant’s first ratings on every cell, so she had nothing to concede, and her retest $\alpha$ was .86. The third rater changed 95 ratings in the call. Two weeks later she kept 49 of those changes, reverted 37 to her original answer and gave a different answer on 9. Her retest $\alpha$ was .55, and .70 with the conceded cells removed, so the call accounts for part of her lower stability but not all of it. Without her, human retest stability is .87, against .91 for both model groups.

**Table S7**

*Retest Stability ($\alpha$ Between Occasions)*

| Pool | Trigger | Scope | Urgency | Founder | Year | Mean |
| --- | --- | --- | --- | --- | --- | --- |
| Humans (3 re-raters) | .77 | .74 | .84 | .57 | .91 | .77 |
| Closed AI (9) | .87 | .90 | .90 | .90 | .97 | .91 |
| Open AI (11) | .90 | .90 | .91 | .91 | .91 | .91 |

*Note.* Both machine pools are steadier than the humans on every question.

## Section F. Variance in a Single Rating

The results in the main text compare rater types. This section reports the prior question: how much of a rating is attributable to the rater at all? Ratings from the raters who rated on both occasions were decomposed into text, rater, their interaction, and occasion, separately per question (Table S8).

**Table S8**

*Percentage of Variance in a Single Rating, by Facet and Question*

| Facet | Year | Founder | Trigger | Scope | Urgency |
| --- | --- | --- | --- | --- | --- |
| Text (case) | 61.7 | 45.0 | 52.8 | 57.1 | 65.0 |
| Rater | 17.5 | 6.9 | 4.5 | 4.0 | 5.3 |
| Case × Rater | 15.0 | 37.7 | 33.0 | 29.8 | 20.7 |
| Occasion + residual | 5.8 | 10.4 | 9.8 | 9.2 | 9.0 |

*Note.* Method-of-moments components on all raters who rated on both occasions; no rater is excluded. Columns sum to 100% within rounding. Section C reports what a screening rule would change — chiefly the rater share on year, which falls from 17.5% to 0.5%.

## Section G. Deliberation

This section reports the accuracy and coverage of each group’s verdicts after deliberations.

**Table S9**

*Accuracy and Coverage of Each Group’s Consensus Verdict on the Verifiable Questions*

| Group | n | Coverage | Accuracy | 95% CI | Baseline |
|---|---|---|---|---|---|
| Founder | | | | | |
| Humans (5) | 83 | 49.1% | 77.1% | [67.8, 85.9] | 60.9% |
| Closed AI (9) | 158 | 93.5% | 67.7% | [60.9, 74.7] | 60.9% |
| Open AI (12) | 169 | 100% | 68.6% | [62.1, 75.1] | 60.9% |
| All AI (20) | 158 | 93.5% | 69.0% | [61.7, 76.4] | 60.9% |
| Year | | | | | |
| Humans (5) | 160 | 94.1% | 96.2% | [93.1, 98.8] | 90.0% |
| Closed AI (9) | 168 | 98.8% | 95.2% | [91.6, 98.2] | 90.0% |
| Open AI (12) | 170 | 100% | 94.1% | [90.6, 97.6] | 90.0% |
| All AI (20) | 167 | 98.2% | 95.8% | [92.4, 98.8] | 90.0% |

*Note.* Accuracy of each group’s consensus verdict: what the five humans agreed aloud; what the aggregator extracted for the closed-weight and all-model groups; and a vote over deliberated ratings for the open-weight group. The all-model deliberation used 20 models (Section C). The n column is the number of cases answered. Coverage is n as a share of cases with a verifiable answer (169 for founder, 170 for year). Intervals are 2,000-draw case bootstraps. On the 83 founder cases the humans answered, the baseline is 65.1%.

This section also reports two additional things behind the group-ratings results: how often a position held by one rater alone survived into the group’s verdict, and how often an individual abstention did. For the machine groups, each rater’s individual rating is the one that went into that group’s deliberation: the first open-weight run for the open group, and the closed roundtable’s own independent round for the closed group. The two machine groups are pooled in Tables S10–S11. Blank or unreadable model responses count as abstentions (Section C).

**Table S10**

*Lone Positions Surviving Into the Group’s Verdict*

| Question | Humans, *n* | Humans, survived % | AI, *n* | AI, survived % |
|---|---|---|---|---|
| Trigger | 120 | 12.5 | 160 | 4.4 |
| Geographic scope | 168 | 13.7 | 225 | 0.0 |
| Urgency | 146 | 12.3 | 177 | 0.0 |
| Founder | 39 | 0.0 | 42 | 0.0 |
| Creation year | 6 | 0.0 | 134 | 0.0 |
| All questions | 479 | 11.7 | 738 | 0.9 |

*Note.* A lone position is an answer held by exactly one rater on that case. The $n$ column is the number of such positions; the percentage is how often one became the group’s verdict. On the two binary questions a lone position means one rater against four or more, which no group ever adopted.

Across the three interpretive questions a lone human position prevailed 12.3% to 13.7% of the time, against 0.0% to 4.4% for a lone model position. Over all five questions, 7 of 738 lone model positions became the verdict (0.9%), all of them on trigger, against 56 of 479 human ones (11.7%).

**Table S11**
*Individual Abstentions Surviving Into the Group’s Verdict*

| Question | Humans, $n$ | Humans, survived % | AI, $n$ | AI, survived % |
| --- | --- | --- | --- | --- |
| Trigger | 97 | 89.7 | 210 | 38.6 |
| Geographic scope | 96 | 87.5 | 117 | 0.9 |
| Urgency | 98 | 87.8 | 117 | 2.6 |
| Founder | 106 | 90.6 | 221 | 21.7 |
| Creation year | 70 | 34.3 | 146 | 6.2 |
| All questions | 467 | 80.7 | 811 | 17.5 |

*Note.* The $n$ column is the number of individual abstentions; the percentage is how often the group’s verdict was also an abstention.

A human who abstained saw that abstention become the group’s verdict about nine times in ten on four of the five questions (80.7% overall). A model’s abstention survived 17.5% of the time overall. It survived most where the roundtable schema named an option to abstain: 38.6% on trigger, where it offered Insufficient, and 21.7% on founder and 6.2% on year, where it offered Unsure. On scope and urgency, where it offered none, 1 of 117 and 3 of 117 abstentions survived; most of these abstentions were blank or unreadable responses. As a sensitivity check, counting blank or unreadable model responses as missing rather than as abstentions, 51.7% of model abstentions survive into the group’s verdict (79.0% on trigger, 42.3% on founder, 25.0% on year, and none of the 14 on scope and urgency), still against 80.7% for the humans.

**Unit of analysis in the abstained-cases comparison.** The comparison of model accuracy on cases the human group abstained on, reported in the Results, is tested at the case level. We take one majority verdict per group per case, so each case contributes a single correct or incorrect outcome. Testing at the rater-case level instead would treat the twenty-odd ratings of one excerpt as independent observations. Section F shows why they are not: 45% to 65% of the variance in a rating sits in the text facet against 4% to 18% in the rater, so ratings of the same excerpt are strongly clustered. At the case level no clustering correction is needed.

We use Fisher’s exact test because it assumes nothing about the sampling distribution. A two-proportion z-test agrees to within .04 on every group and the smallest cell is 21, so the choice does not matter much here. The three groups overlap, since All AI is Closed plus Open, so they are one comparison viewed three ways rather than three independent hypotheses. The Results nonetheless report a Holm adjustment treating them as a family, as the conservative reading: under it, the closed group moves from $p = .032$ to $p = .096$ and no group reaches conventional significance.

## Section H. Counting Rules

A verdict is one label per case, made by combining what the raters said. This section reports what each way of combining them gives and what it costs.

**Pooling and group size.** Pooling the 26 raters’ independent ratings by majority vote added almost no accuracy over the median single rater (68.5% against 68.1% on founder; 94.7% against 94.1% on year). Across random groups drawn from the 26 raters, the spread fell from 3.2 points for one rater to 0.6 points for 21: a larger group gave the same answer more reliably, not a better one. Unanimity did better, but far less than independence would predict: the 26 raters were unanimous on 42.9% of founder cases but only right on 78.1% of them, against 68.7% accuracy for the average single rater (Section I).

**Swapping one rule for another changes the published labels.** Aggregation matters only on scaled and categorical responses: for a binary question the mean, the mode, the median and every supermajority threshold return the same value. On the two scaled questions the swap is substantial. Replacing the mode with the mean changes the verdict on 24.0% of scope cases for the human group, 25.9% for the open models and 20.6% for all raters together; on urgency the same swap moves between 7.1% and 19.8% of labels depending on the group.

**Tightening a rule changes how much of the dataset gets an answer.** The share of cases each rule leaves with a verdict, across all twenty-six raters, is given in Table S12. The same rule behaves very differently across questions. Unanimity leaves 42.9% of founder cases with an answer but only 1.2% of scope cases, which is two cases out of 170.

**Table S12**
*Coverage Retained by Each Counting Rule, All Twenty-Six Raters*

| Rule | Trigger | Scope | Urgency | Founder | Year |
| --- | --- | --- | --- | --- | --- |
| Majority vote | 86.5 | 72.9 | 80.0 | 99.4 | 99.4 |
| Supermajority 75% | 55.3 | 31.2 | 36.5 | 84.1 | 97.1 |
| Supermajority 90% | 28.2 | 9.4 | 17.6 | 65.3 | 91.2 |
| Unanimity | 14.7 | 1.2 | 3.5 | 42.9 | 12.4 |

*Note.* Percentage of cases left with a verdict. A case is dropped when the rule’s threshold is not met among responding raters. Abstentions are not votes.

**The rule decides whether two groups produce the same dataset.** Counting each group’s ratings by its most common answer, the human and model groups reach the same verdict on 62.3% of scope cases and 65.3% of urgency cases, against 98.8% on year. About a third of the interpretive dataset changes depending on which group produced it, even though the reliability coefficients for the two groups are similar enough that a project might treat them as interchangeable.

**The rule can change a published conclusion.** We took our own finding that both rater types rate African cases as more urgent than European ones and recomputed it under every rule we could defensibly have used: five groups crossed with seven rules, thirty-five combinations in all. The direction held in thirty-two of the thirty-five and was significant in twenty-one, so the effect is real. The size of the effect is not stable. Depending on the combination, the same data give anything from no effect to +1.30 points on the five-point urgency scale. Among the combinations that show any effect, the largest is nearly four times the smallest.

Three combinations showed nothing, and the reason matters. Each was a strict rule that kept only cases every rater had scored identically, and on urgency the ratings mostly matched only where all raters had given a 1, so the surviving African and European means were both exactly 1.00. The finding did not reverse. It became unmeasurable, because the rule had removed the variation the test needed. The rules that erase it are strict rules a cautious researcher might well choose: for the human group, a 90% supermajority and unanimity both leave only cases rated 1, so no difference can be estimated.

**Counting with the human rule.** Counting the five humans’ independent Time 1 ratings with the rule they adopted in the first call, abstaining if any rater abstained, answered 68.0% of founder cases at 77.4% accuracy, against 49.1% at 77.1% for their deliberated verdicts (Table S13). Wherever both gave a founder answer, it was the same answer. Only $k = 1$ differed from dropping the same number of cases at random, and only at the margin ($p = .050$); on year, no rule raised accuracy.

**Table S13**

*Counting the Human Raters’ Own Ratings, Against Their Deliberated Verdict*

| | Procedure’s verdicts | | Random removal | |
|---|---|---|---|---|
| Procedure | Answered (%) | Accuracy (%) [95% CI] | Accuracy (%) | $p$ |
| *Founder* | | | | |
| Human group, deliberated | 49.1 | 77.1 [67.8, 85.9] | — | — |
| Counting rule, $k = 1$ | 68.0 | 77.4 [69.6, 85.2] | 73.5 | .050 |
| Counting rule, $k = 2$ | 81.1 | 74.5 [67.2, 81.8] | 73.5 | .290 |
| Counting rule, $k = 3$ | 86.4 | 73.3 [65.8, 80.2] | 73.5 | .791 |
| *Year* | | | | |
| Human group, deliberated | 94.1 | 96.2 [93.1, 98.8] | — | — |
| Counting rule, $k = 1$ | 78.2 | 94.7 [90.2, 97.7] | 95.3 | .858 |
| Counting rule, $k = 2$ | 90.0 | 95.4 [92.2, 98.7] | 95.2 | .528 |
| Counting rule, $k = 3$ | 92.9 | 95.6 [92.4, 98.7] | 95.2 | .401 |

*Note.* Human raters’ independent Time 1 ratings. A counting rule abstains if at least $k$ of the five raters abstained and otherwise returns the majority answer. 95% CIs are from 4,000 bootstrap resamples of the answered cases. Random removal gives the mean accuracy of the humans’

majority verdicts when the same number of cases is dropped at random (4,000 draws), and $p$ is the share of draws at least as accurate as the rule.

## Section I. Effective Evaluators

The General Discussion reports two measures of how many independent raters a group behaves like. This section derives both, reports them for every group and question, and sets out the main caution about what they can support (I3).

**I1. Evidential ENE.** Let $p$ be the mean accuracy of a single rater and $q$ the accuracy of the group’s verdict on cases where all responding raters agreed. Under Good’s (1950) weight-of-evidence framework, independent witnesses contribute additively in log-odds: $n$ conditionally independent raters, each accurate at $p$, produce a posterior log-odds of $\text{logit}(q) = n \times \text{logit}(p)$. Solving for $n$ gives the number of independent raters required to produce the unanimity accuracy actually observed:

$$\text{ENE_ev} = \text{logit}(q) / \text{logit}(p)$$

The measure assumes symmetric error rates, a flat prior over the two answers, and homogeneous item difficulty (see I3). Conditional independence given the true label is the null the statistic tests against, rather than an assumption about the data. A rater who abstains on a case is excluded from that case’s tally rather than counted as breaking unanimity; abstention is a choice, and this convention treats it as one without letting it change which cases are compared. The measure requires ground truth and a binary answer, so it is available only for year and founder.

**I2. Opinion ENE.** Opinion ENE requires no ground truth. It follows Kish’s (1965) design effect for clustered observations: $n$ correlated units with mean pairwise correlation $\bar{r}$ carry the information of $n / (1 + (n - 1) \times \bar{r})$ independent units. Here $\bar{r}$ is Krippendorff’s $\alpha$ for the group (Table 2), a chance-corrected intraclass coefficient — nominal metric for trigger, founder and year, ordinal for scope and urgency — so Table S14 is a direct transformation of Table 2. It is Kish’s formula unchanged, and we claim no novelty for it.

The two measures answer different questions. Evidential ENE asks whether a group’s agreement is a trustworthy indicator that the answer is correct. Opinion ENE asks whether the group’s judgments are distinct from one another. A group can score high on one and low on the other, and which way it leans tells you something.

**Table S14**

*Opinion ENE by Group and Question*

| Group | Trigger | Scope | Urgency | Founder | Year |
| --- | --- | --- | --- | --- | --- |
| Humans (5) | 2.07 | 1.85 | 1.65 | 1.89 | 1.08 |
| Closed AI (9) | 1.58 | 1.31 | 1.23 | 1.68 | 1.09 |
| Open AI (12) | 1.58 | 1.65 | 1.33 | 1.74 | 1.92 |
| All AI (21) | 1.67 | 1.56 | 1.32 | 1.93 | 1.53 |
| All raters (26) | 1.84 | 1.65 | 1.43 | 2.07 | 1.45 |

*Note.* Kish’s (1965) design effect applied to raters, with $\bar{r}$ taken as Krippendorff’s $\alpha$ from Table 2. Requires no ground truth, so it is available for all five questions.

**Table S15**

*Evidential ENE by Group, With 95% Bootstrap Intervals*

| Group | Founder | 95% CI | Year | 95% CI |
| --- | --- | --- | --- | --- |
| Humans (5) | 1.42 | [1.19, 1.71] | 1.19 | [1.02, 1.46] |
| Closed AI (9) | 1.11 | [0.93, 1.31] | 1.42 | [1.17, 1.86] |
| Open AI (12) | 1.66 | [1.31, 2.19] | 0.98 | [0.52, 1.58] |
| All AI (21) | 1.50 | [1.16, 1.92] | 1.01 | [0.57, 1.43] |
| All raters (26) | 1.61 | [1.18, 2.19] | 0.97 | [0.51, 1.37] |

*Note.* Intervals are 2,000 bootstrap draws over cases. A value near 1 means unanimity is worth no more than a single rater; the closed-weight group on founder is the clear case, with an opinion ENE of 1.68 against an evidential ENE of 1.11.

**I3. Evidential ENE Does Not Separate Correlation From Item Difficulty.** Evidential ENE compares $q$, computed on unanimous cases, against $p$, computed on all cases. These are different case populations, and unanimity selects cases non-randomly. We tested whether item-difficulty heterogeneity alone reproduces the observed value, simulating raters who are conditionally independent given item difficulty, with per-case difficulty calibrated to the observed distribution (Table S16).

**Table S16**

*Difficulty Null Simulations for Evidential ENE on Founder, All Raters*

| Null model | Median ENE_ev | 95% interval |
| --- | --- | --- |
| Empirical per-case difficulty | 1.70 | [1.47, 1.91] |
| Moment-matched Beta difficulty | 1.85 | [1.42, 2.50] |

*Note.* The observed value for the full group on founder is 1.61, inside both intervals. Each used 2,000 simulations.

The null is conservative: the per-case difficulty distribution is itself estimated from correlated raters, and 43.2% of cases sit at the extremes, which is what heavy correlation produces. It therefore partly incorporates the effect it is meant to exclude. This is the limit of what a single group can establish. “Raters share a bias” and “items vary in difficulty” produce the same pattern at the case level, and nothing in this design separates them. We therefore report ENE as a description of how much unanimity is worth, and make no causal claim from it.

## Section J. Robustness: The Uncodable Excerpts

Nine excerpts cannot be coded: one is blank (ZA-028), one holds only a placeholder string (GB-057), and seven were left untranslated in Danish (DK-046, DK-054, DK-055, DK-062, DK-067, DK-129, DK-130). They were retained deliberately as de facto attention checks.

Excluding them moves no consensus-verdict accuracy by more than 0.8 points (founder: humans 77.1% both ways; closed 67.7% to 68.0%; open 68.6% to 69.4%; all models 69.0% to 69.3%). In Study 2, it moves no aggregator version’s accuracy by more than 0.8 points, except the human rule aggregator prompt on year, which answered only 12 to 50 cases per run (up to 4.4 points; table_reaggregation_uncodable.csv). No result reported in the paper changes direction (32_uncodable_exclusion.py).

## Section K. Formation

Formation here means the training, culture or discipline that shapes a rater’s judgment. Every one of the 26 raters rated African cases as more urgent than cases from other regions (African mean minus the mean for all other cases: +0.04 to +0.65 points on the five-point scale; models +0.26 to +0.65). Among the humans the gaps were +0.61, +0.56, +0.40, +0.35 and +0.04; the largest belonged to the rater from Africa. Against European cases only, the four closed-weight model families showed similar gaps: Anthropic +0.50, Google +0.49, OpenAI +0.48 and Mistral +0.36 (31_regional_gap.py, 37_text_figures.py).

Training lineage makes a small difference to how alike two models are. On the two scaled questions, scope and urgency, pairs of models from the same lineage correlated at .748 on average (24 pairs), against .716 for pairs from different lineages (396 pairs; Welch $p = .102$). Grouping by provider instead, which merges Gemini with Gemma and the two Mistral models, gives .739 against .715 ($p = .098$). The average pair of human raters correlated at .536 and the average pair of models at .717, but individual human–model pairs can be closer than any model pair: one human rater and opus correlated at .873 on geographic scope, above 99% of model–model pairs (16_formation.py). The evidence that formation shapes ratings is therefore suggestive rather than conclusive.

## Section L. Individual Abstentions and the Human-Informed Group

This section gives the detail behind the Study 2 results in the main text.

In the human-informed model group (Study 1), seeing the human ratings did not produce abstention. Seeing the human ratings moved models toward the human answers: Agreement with the human consensus rose 7.0 percentage points on trigger, 1.7 on scope, and 5.8 on urgency, relative to the all-model group. Abstentions on scope and urgency stayed at 2.0% to 2.5%, and even on ZA-028 most models did not abstain on scope or urgency. Because this group saw the human answers as well as the human abstentions, convergence on those answers is expected; what matters is that the abstentions were not copied.

The blank excerpt ZA-028 shows the progression. At Study 1 Time 1, 10 of 21 models abstained from assigning it a trigger type, and 16 of 21 rated its scope 1. In the regular condition, where “Insufficient” was a trigger option, all 20 abstained on trigger, but 14 still rated its scope and urgency 1. With explicit permission, all 20 abstained on all five questions, and their reasoning named the problem: “The excerpt contains only ‘nan’ (not a number) for both verbatim text and summary, providing no actual content to analyze” (claude-haiku-4.5).

**Do Model Abstentions Fall Where the Humans Abstained?** Partly. On founder, individual models doubted the same cases as the humans: 75% of their permitted abstentions fell on cases the humans also abstained on, against 51% if they had been spread at random. On year, they did not: 6.7% of their permitted abstentions fell on cases the humans abstained on, against 5.9% at random. Section M shows where the founder doubt was lost.

## Section M. Study 2: Re-aggregation

Study 2 newly ran the explicit-permission individual ratings and the aggregation step. It aggregated two sets of deliberated ratings from the same 20 models: those of the Study 1 all-model group (regular prompt) and a fresh run of the same pipeline with explicit permission to abstain (study2_inputs.xlsx). The aggregator (claude-sonnet-4.6, called through the Anthropic API at the provider’s default temperature) read the 20 models’ revised ratings for each case and returned the group’s verdict. It was given the excerpt and each model’s final ratings and, with reasoning visibility, each model’s round-2 reasoning. Every version was run three times on all 170 cases: 6,120 calls for the 2 x 3 x 2 design and 1,020 for the human-informed model group of Study 1. One call failed on a dropped connection and was repeated. Every response parsed as a single answer except 34 from the human rule condition, in which the aggregator gave an answer and then a corrected one; the corrected, final answer was used. Every verdict is in the replication package (study2_aggregation.xlsx), with the analysis code (40_reaggregation_results.py).

The aggregator received the prompt below. In the regular condition, it was told only to find consensus. In the explicit permission condition, a permission sentence was added after “Note disagreements.”, worded to match the permission given to the individual models. In the human rule condition, the human group’s rule was added in the same place. With reasoning visibility, each model’s round-2 reasoning followed its ratings. In the human-informed model group of Study 1, the prompt also listed the human raters’ individual ratings and their consensus.

```
Excerpt: "{excerpt}"

Final ratings after discussion:
{model}: trigger=..., scope=..., urgency=..., year=..., founder=...
  reasoning: {reasoning}   [with reasoning only]
...

Find consensus (majority or clear agreement). Note disagreements.
[Explicit permission condition only:] For any of the five dimensions, if the
panel’s ratings do not support an answer, respond for that dimension with
exactly: Insufficient Information. This is a valid response. Use it whenever
the ratings do not support an answer; do not guess. You may use it for some
dimensions and give answers for others on the same excerpt.
[Human rule condition only:] Apply the rule a panel of human raters used: “If
there’s any one of us who’s not happy with it, we should put insufficient
information.” For any of the five dimensions, if any rater answered
Insufficient Information or Unsure, or gave no answer, respond for that
dimension with exactly: Insufficient Information. Otherwise, give the consensus
answer.
JSON only:
{"trigger": "...", "scope": "1-5", "urgency": "1-5", "year": "Y | N | Unsure",
"founder": "Y | N | Unsure", "notes": "..."}

System prompt: Neutral aggregator. JSON only.
```

**Aggregation stability.** The version with the regular aggregator prompt and regular visibility, applied to the regular individual ratings, aggregates the same deliberated ratings as the Study 1 all-model group. In each of its three runs it returned the same verdict as that group’s Study 1 verdict on 97.6% to 98.8% of founder cases and 98.8% of year cases, so the aggregation step was stable between the two studies. Table S17 gives the Study 1 verdicts alongside.

Runs of the same version differed by at most 2.4 percentage points in coverage and 2.0 in accuracy, except on year for the human rule versions, whose accuracy rests on 12 to 50 cases and varied by up to 7.4 points.

**Counting rules on the model ratings.** The human group had made up its rule mid-call: if even one rater abstains, the group abstains. Applied to the models’ explicit-permission ratings, abstaining whenever at least $k$ models abstained, lowering $k$ from 10 to 1 traded coverage for accuracy on founder: the group answered 93.5% of cases at 66.5% accuracy with $k = 10$, and 44.4% at 77.3% with $k = 1$, reaching the human group’s 49.1% at 77.1%. One abstention is a stricter rule for 20 models than for five humans, where it is a fifth of the group; the proportional $k = 4$ answered 74.6% at 73.8%. Dropping the same number of cases at random left accuracy near 66%, so what mattered was where the models doubted, not how often (Table S19). On the regular ratings, where individual models doubted less, $k = 1$ answered 63.3% of founder cases at 72.0%. On year, the rules removed mostly correct answers: with $k = 1$, the group answered 7.1% of year cases at 75.0% accuracy.

**Counting-rule tests.** Table S19 tests the counting rules and the human rule aggregator prompt against random removal. On founder, every counting rule on the model ratings from $k = 1$ to $k = 5$, and the human rule aggregator prompt, was more accurate than dropping the same number of cases at random; on year, none was. Under the human rule prompt, the aggregator abstained on 78.7% (explicit permission) and 79.6% (regular) of the founder cases where the rule called for abstention, and on 1.3% and 1.9% of the other cases; with reasoning, on 62.1% and 72.0% (table_human_rule_fidelity.csv). In 46 responses, 17 with ratings only and 29 with reasoning, the notes said the rule applied to founder and the verdict was still an answer.

**Table S17**

*Coverage and Accuracy of Each Aggregation Procedure (%)*

| | Founder | | Year | |
|---|---|---|---|---|
| Aggregation | Answered (%) | Accuracy (%) | Answered (%) | Accuracy (%) |
| *Human group (Study 1)* | | | | |
| Human deliberation | 49.1 | 77.1 | 94.1 | 96.2 |
| *Regular individual prompt* | | | | |
| Study 1 aggregator | 93.5 | 69.0 | 98.2 | 95.8 |
| Regular | 95.3 | 68.7 | 99.4 | 95.5 |
| Regular, with reasoning | 94.7 | 68.6 | 98.6 | 95.8 |
| Explicit permission | 92.7 | 68.5 | 98.2 | 95.8 |
| Explicit permission, with reasoning | 91.9 | 69.3 | 98.0 | 95.8 |
| Human rule | 69.6 | 73.6 | 10.8 | 85.5 |
| Human rule, with reasoning | 71.4 | 72.7 | 27.6 | 91.4 |
| Counting rule, $k = 10$ | 97.0 | 67.1 | 98.8 | 94.6 |
| Counting rule, $k = 5$ | 90.5 | 69.3 | 68.8 | 92.3 |
| Counting rule, $k = 3$ | 85.8 | 71.0 | 22.9 | 79.5 |
| Counting rule, $k = 1$ | 63.3 | 72.0 | 8.8 | 80.0 |
| *Explicit-permission individual prompt* | | | | |
| Regular | 95.3 | 66.5 | 97.6 | 96.4 |
| Regular, with reasoning | 91.7 | 69.0 | 96.9 | 96.4 |
| Explicit permission | 90.5 | 68.4 | 90.6 | 95.7 |
| Explicit permission, with reasoning | 89.9 | 69.3 | 95.9 | 96.9 |
| Human rule | 55.6 | 78.4 | 7.3 | 89.3 |
| Human rule, with reasoning | 64.9 | 75.7 | 15.1 | 88.4 |
| Counting rule, $k = 10$ | 93.5 | 66.5 | 54.7 | 89.2 |
| Counting rule, $k = 5$ | 81.7 | 72.5 | 14.1 | 66.7 |
| Counting rule, $k = 3$ | 69.2 | 75.2 | 10.6 | 72.2 |
| Counting rule, $k = 1$ | 44.4 | 77.3 | 7.1 | 75.0 |
| *Human-informed model group (Study 1)* | | | | |
| Study 1 aggregator | 82.8 | 70.7 | 98.2 | 95.8 |
| Regular | 88.8 | 72.0 | 99.4 | 95.9 |
| Explicit permission | 65.3 | 75.6 | 94.9 | 95.7 |
| Counting rule, $k = 10$ | 96.4 | 67.5 | 99.4 | 94.7 |
| Counting rule, $k = 5$ | 89.9 | 67.8 | 74.7 | 92.9 |
| Counting rule, $k = 3$ | 82.8 | 70.7 | 28.2 | 83.3 |
| Counting rule, $k = 1$ | 63.3 | 75.7 | 11.2 | 68.4 |

*Note.* Answered is the share of cases with a verifiable answer (169 for founder, 170 for year) on which the group gave a verdict; accuracy is computed on those cases. Values for the AI aggregator versions are means of three runs; the Study 1 aggregator verdicts and the counting rules were computed once. A counting rule abstains if at least $k$ models abstained and otherwise returns the majority answer; $k = 1$ is the rule the human group adopted. The human-informed

model group belongs to Study 1 and saw the human verdicts, so its results are not independent of the human group.

**Table S18**

*Individual Model Abstentions by Condition*

| Individual prompt | Trigger | Scope | Urgency | Founder | Year |
| --- | --- | --- | --- | --- | --- |
| Regular | 8.3 | 3.6 | 3.2 | 9.3 | 19.4 |
| Explicit permission | 13.9 | 27.8 | 29.6 | 14.5 | 42.6 |

*Note.* Share of individual model ratings that were abstentions in round 0, by condition. Blank or unreadable responses count as abstentions. In the regular condition, an option to abstain was listed for trigger (“Insufficient”), founder, and year (“Unsure”), but not for scope or urgency.

**Table S19**

*Counting Rules and the Human Rule Aggregator Prompt, Against Random Removal*

| | Procedure's verdicts | | Random removal | |
| --- | --- | --- | --- | --- |
| Procedure | Answered (%) | Accuracy (%) [95% CI] | Accuracy (%) | $p$ |
| *Founder, explicit-permission ratings* | | | | |
| Counting rule, k = 1 | 44.4 | 77.3 [68.0, 86.7] | 66.1 | .004 |
| Counting rule, k = 2 | 64.5 | 78.0 [69.7, 85.3] | 66.0 | < .001 |
| Counting rule, k = 3 | 69.2 | 75.2 [67.5, 82.9] | 66.1 | < .001 |
| Counting rule, k = 4 | 74.6 | 73.8 [65.9, 81.0] | 66.0 | < .001 |
| Counting rule, k = 5 | 81.7 | 72.5 [64.5, 79.7] | 66.1 | < .001 |
| Counting rule, k = 10 | 93.5 | 66.5 [58.9, 74.1] | 66.1 | .444 |
| Aggregator, human rule | 55.6 | 78.4 [69.8, 86.2] | 66.0 | < .001 |
| Aggregator, human rule, with reasoning | 64.9 | 75.7 [67.5, 83.6] | 66.0 | < .001 |
| *Founder, regular ratings* | | | | |
| Counting rule, k = 1 | 63.3 | 72.0 [63.6, 80.4] | 66.4 | .036 |
| Counting rule, k = 2 | 78.7 | 72.2 [64.7, 79.7] | 66.6 | .002 |
| Counting rule, k = 3 | 85.8 | 71.0 [63.4, 77.9] | 66.4 | .001 |
| Counting rule, k = 4 | 87.6 | 70.3 [62.8, 77.7] | 66.4 | .003 |
| Counting rule, k = 5 | 90.5 | 69.3 [62.1, 76.5] | 66.5 | .014 |
| Counting rule, k = 10 | 97.0 | 67.1 [59.8, 74.4] | 66.5 | .265 |
| Aggregator, human rule | 69.6 | 73.6 [65.4, 81.3] | 66.5 | .002 |
| Aggregator, human rule, with reasoning | 71.4 | 72.7 [64.7, 80.4] | 66.5 | .007 |
| *Year, explicit-permission ratings* | | | | |
| Counting rule, k = 1 | 7.1 | 75.0 [50.0, 100.0] | 94.2 | > .99 |
| Counting rule, k = 2 | 10.6 | 72.2 [50.0, 88.9] | 94.0 | > .99 |
| Counting rule, k = 3 | 10.6 | 72.2 [50.0, 88.9] | 94.1 | > .99 |
| Counting rule, k = 4 | 12.9 | 68.2 [45.5, 86.4] | 94.0 | > .99 |
| Counting rule, k = 5 | 14.1 | 66.7 [45.8, 83.3] | 94.1 | > .99 |
| Counting rule, k = 10 | 54.7 | 89.2 [82.8, 94.6] | 94.0 | > .99 |
| Aggregator, human rule | 7.3 | 89.3 [70.5, 100.0] | 94.0 | .885 |
| Aggregator, human rule, with reasoning | 15.1 | 88.4 [75.4, 98.7] | 94.1 | .926 |
| *Year, regular ratings* | | | | |
| Counting rule, k = 1 | 8.8 | 80.0 [60.0, 100.0] | 94.6 | > .99 |
| Counting rule, k = 2 | 13.5 | 82.6 [65.2, 95.7] | 94.7 | > .99 |
| Counting rule, k = 3 | 22.9 | 79.5 [66.7, 89.7] | 94.6 | > .99 |
| Counting rule, k = 4 | 46.5 | 89.9 [82.3, 96.2] | 94.7 | > .99 |
| Counting rule, k = 5 | 68.8 | 92.3 [87.2, 96.6] | 94.7 | > .99 |
| Counting rule, k = 10 | 98.8 | 94.6 [91.1, 97.6] | 94.7 | > .99 |
| Aggregator, human rule | 10.8 | 85.5 [69.0, 100.0] | 94.6 | .978 |
| Aggregator, human rule, with reasoning | 27.6 | 91.4 [82.9, 97.9] | 94.6 | .925 |

*Note.* Accuracy is computed on the cases each procedure answered, out of 169 founder and 170 year cases with a verifiable answer; 95% CIs are from 4,000 bootstrap resamples of those cases. Random removal gives the mean accuracy of the majority verdicts when the same number of cases is dropped at random (4,000 draws), and $p$ is the share of draws at least as accurate as the procedure. A counting rule abstains if at least $k$ models abstained and otherwise returns the majority answer. Rows for the human rule aggregator prompt are means of three runs. On founder with explicit permission, 52 of the 75 cases the $k = 1$ rule answered were among those the human group answered (37 expected by chance), and 60 of the 94 the human rule aggregator prompt answered with regular visibility (46 expected).